\let\BatteryKernelLabel\label
\documentclass[aps,pra,10pt,twocolumn,superscriptaddress,longbibliography,nofootinbib,showkeys]{revtex4-2}

\usepackage{amsmath,amssymb,amsthm}
\usepackage{bm}
\usepackage{graphicx}
\usepackage{xcolor}
\usepackage{xurl}
\usepackage{microtype}
\usepackage{pgfplots}
\usepgfplotslibrary{groupplots}
\pgfplotsset{compat=1.18}
\IfFormatAtLeastTF{2023-06-01}{\let\label\BatteryKernelLabel}{}
\usepackage{etoolbox}
\makeatletter
\patchcmd{\@bibdataout@aps}{author="08",editor="1",pages="0",title="0"}
  {author="48",editor="1",pages="0",title="0"}{}{}
\makeatother
\definecolor{paperlink}{HTML}{1F7A70}%
\usepackage[colorlinks=true,linkcolor=paperlink,citecolor=paperlink,urlcolor=paperlink]{hyperref}

\newcommand{\ket}[1]{\lvert #1\rangle}
\newcommand{\bra}[1]{\langle #1\rvert}
\newcommand{\ketbra}[2]{\lvert #1\rangle\!\langle #2\rvert}
\newcommand{\Tr}{\operatorname{Tr}}
\newcommand{\E}{\mathbb{E}}
\newcommand{\id}{\mathbb{I}}
\newcommand{\rvec}{\vec r}
\newcommand{\pbar}{\bar p}
\newcommand{\Perr}{P_{\mathrm{err}}}
\newcommand{\logit}{\operatorname{logit}}

\newtheorem{theorem}{Theorem}
\newtheorem{lemma}{Lemma}
\newtheorem{proposition}{Proposition}

\begin{document}

\title{Residual \texorpdfstring{$ZZ$}{ZZ} coupling as a thermodynamic resource for daemonic work extraction from a quantum battery}

\author{Seyed Navid Elyasi}
\email{elyasi@chalmers.se}
\thanks{ORCID: \href{https://orcid.org/0009-0008-2562-9039}{0009-0008-2562-9039}.}
\affiliation{Department of Electrical Engineering, Chalmers University of Technology, Gothenburg, Sweden}

\date{\today}

\begin{abstract}
Maxwell’s demon illustrates how information about a physical system can be used to increase the work extracted from it. In quantum batteries, this principle can be exploited by monitoring the battery’s surroundings and using the resulting measurement record to guide the work extraction process. Building on our previous work on daemonic work extraction\cite{Elyasi2025}, we exploit the naturally occurring residual \(ZZ\) coupling between a quantum battery and its neighbouring qubits in a superconducting quantum processor. Taking advantage of the star-shaped connectivity of IBM’s Nighthawk chip, the neighbouring qubits act as environmental probes, providing information about the battery occupation through Ramsey measurements. This information is then used to select the work extraction unitary in real time, allowing the operation to adapt to the measurement outcomes. After charging and sensing cycles on chip, we find a clear increase in the estimated extracted work when feedback is used compared with a fixed operation. In this way, we show how a coupling normally regarded as an unwanted source of crosstalk can instead be turned into a useful resource for quantum thermodynamics.
\end{abstract}

\maketitle

\section{Introduction}
\label{sec:intro}

Quantum batteries are quantum systems defined to store energy and release it as useful work~\cite{Alicki2013,Campaioli2024}. Their charging and discharging processes can benefit from quantum coherence, correlations and interactions between their constituents~\cite{QBBinder2015,QBAndolina2019,QBFrancica2020}. The maximum work that can be extracted from a quantum state through unitary operations is known as its ergotropy~\cite{Allahverdyan2004}. Much of the research on quantum batteries has focused on enhancing charging power through collective interactions and understanding the limits imposed by different interaction regimes~\cite{QBBinder2015,QBCampaioli2017,QBFerraro2018,QBJuliaFarre2020,QBGyhm2022}. These ideas have also been explored experimentally through charging protocols in superconducting qubits and organic microcavities, and through studies of charging pulses and cyclic batteries on superconducting quantum processors~\cite{QBHu2022,QBQuach2022,QBGemme2022,QBRazzoli2025}.

In practice, a quantum battery interacts with its surroundings, and processes such as dissipation, relaxation and environmental memory can influence both the stored energy and the work available for extraction~\cite{QBFarina2019,QBMorrone2023,QBMayo2022}. However, the surroundings can also carry useful information about the battery. By measuring a system correlated with the battery, one can use this information to decide how the battery should be discharged~\cite{Francica2017,Morrone2023}. This is the idea behind daemonic work extraction, inspired by Maxwell's demon~\cite{Maruyama2009,Sagawa2008,Landauer1961}. Since quantum measurements can also modify the state, both the information gained and the measurement back-action enter the description of the extraction process~\cite{WisemanMilburn2009,Elouard2017}. The average ergotropy of the battery states conditioned on the measurement outcomes defines the daemonic ergotropy~\cite{Francica2017}. By choosing the extraction unitary separately for each conditional state, one can potentially recover more work than from the unconditional state alone~\cite{FBAlbarelli2024,WisemanMilburn2009}.

Measurements and feedback have been considered during charging to enhance or stabilize the stored energy~\cite{Mitchison2021,QBGherardini2020,QBYao2022}, while daemonic work extraction has been studied for batteries coupled to continuously monitored environments and batteries charged through thermalization with a monitored charger~\cite{Morrone2023,Cenedese2026,ArayaSatriani2024}. The connection between information and work has also been established through generalized fluctuation relations for classical and quantum feedback protocols~\cite{FBSagawa2010,FBSagawa2012,FBFuno2013}, with the complete thermodynamic balance accounting for the cost of acquiring, storing and erasing the measurement record~\cite{FBSagawa2009,FBLandi2021}.

Repeated-interaction models offer a natural framework for studying monitored quantum batteries~\cite{QBCiccarello2022,QBLandi2021}. In these models, the environment is represented by successive auxiliary systems interacting with the battery, reproducing continuous Markovian dynamics in the appropriate limit and allowing for environmental memory through correlations between auxiliaries~\cite{QBAttal2006,QBCiccarello2022,QBCattaneo2022,QBCiccarello2013}. Such models have been used to investigate charging power, Bayesian charging decisions and fluctuations in battery efficiency~\cite{QBSeah2021,QBSalvia2023,QBLandi2021,QBBarra2022}. Here, the auxiliary systems serve as probes whose measurement outcomes are used at the extraction stage.

\begin{figure}[t]
\centering
\includegraphics[width=\columnwidth]{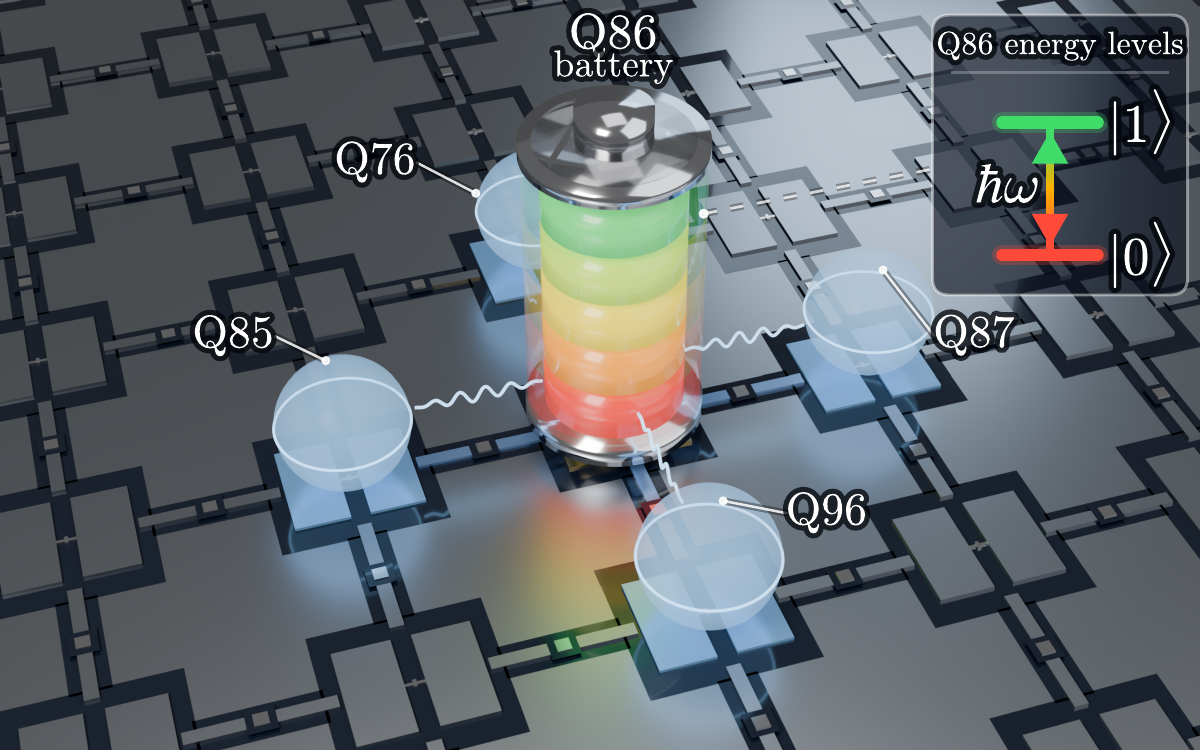}
\caption{The battery transmon (Q86) and its four neighbouring spectator qubits (Q76, Q85, Q87, and Q96) on IBM Phoenix. Through the residual \(ZZ\) coupling (wavy lines), the spectator qubits accumulate phases that depend on the battery occupation. The Blender rendering is schematic and is not an official IBM render; the geometry is illustrative. The energy-level diagram shows the two battery states, \(\ket{0}\) and \(\ket{1}\), separated by \(\hbar\omega\), with the ground-state energy set to zero.}
\label{fig:phoenix-chip}
\end{figure}

Feedback-controlled quantum thermodynamics has been explored experimentally using nuclear spins, cavity quantum electrodynamics and trapped ions~\cite{FBCamati2016,FBNajera2020,FBStahl2026}, as well as superconducting circuits implementing explicit quantum memories and measurement-conditioned extraction drives~\cite{Cottet2017,FBMasuyama2018,FBNaghiloo2018}. In the context of quantum batteries, Yu et al.\ investigated the role of a Maxwell demon during the charging of a superconducting quantum battery~\cite{Yu2024DemonBattery}. In our previous experiment, we implemented collisions between a quantum battery and auxiliary qubits, whose measurement outcomes were used to select the final extraction unitary~\cite{Elyasi2025}. There, the interactions were explicitly programmed to generate the required correlations, while residual crosstalk was treated as negligible. In the present work, we take advantage of the interactions that are already present in the processor.

In particular, we exploit the residual $ZZ$ coupling between the battery and its neighbouring transmons. Although the occupation-dependent frequency shifts arising from this coupling are normally regarded as an unwanted source of crosstalk~\cite{Mundada2019}, spectator qubits have also been proposed as probes for processor calibration~\cite{Majumder2020}. We use these frequency shifts for work extraction. During a common idle period, the spectators accumulate phases that depend on the battery occupation, allowing us to infer its state through Ramsey measurements~\cite{HW_Ramsey1950} and select the extraction unitary in real time. We implement this protocol on IBM Phoenix, taking advantage of the connectivity between the battery and its neighbouring qubits~\cite{IBMPhoenix2026}, as shown in Fig.~\ref{fig:phoenix-chip}.

The information acquired by the spectators depends not only on the battery occupation but also on how long the battery remains in its excited state~\cite{HW_Jurcevic2022}. A single battery relaxation event therefore affects the phases accumulated by all spectators, introducing correlations between their measurement outcomes even when detector errors are independent. We account for these correlations through a joint likelihood and use Bayesian inference to estimate the final battery occupation~\cite{Rabiner1989}. For independent charging phases, uniformly distributed and unknown to the controller, the conditional battery states remain diagonal in the energy basis. The optimal extraction operation then reduces to a choice between flipping the battery and leaving it unchanged. Under these conditions, the ideal daemonic gain is given by the reduction in the minimum probability of incorrectly inferring the battery occupation, multiplied by its energy gap.

To investigate this gain experimentally, we compare circuits with identical charging and sensing sequences, differing only in the choice of the final extraction operation. The conditional circuit uses the two most recent spectator measurement outcomes to select the extraction unitary in real time, with a single outcome available after the first cycle. We compare the estimated extracted work with theoretical predictions for the implemented extraction rules. After sixteen charging and sensing cycles, we observe a clear increase in the estimated extracted work with feedback compared with a fixed operation. Our results show how residual $ZZ$ coupling, normally regarded as a source of unwanted crosstalk~\cite{Mundada2019,HW_Ku2020,HW_Krinner2020}, can instead be used as a resource for daemonic work extraction without engineering additional sensing interactions.

The paper is organized as follows. Section~\ref{sec:metrics} introduces the work and ergotropy measures, and Sec.~\ref{sec:model} describes the charging and sensing protocol. Sections~\ref{sec:daemonic}--\ref{sec:viability} develop the conditional dynamics and establish the connection between information and extractable work. Section~\ref{sec:numerics} presents the theoretical predictions for the implemented extraction rules, while Sec.~\ref{sec:implementation} compares these predictions with the experimental results.

\section{Work and ergotropy}
\label{sec:metrics}

We quantify the work extracted from a battery in terms of its change in energy during the extraction operation. For a battery initially in a state $\varrho$ with Hamiltonian $H$, a unitary operation $U$ takes the state to $U\varrho U^\dagger$. Assuming that the Hamiltonian is the same before and after the operation, the extracted work is
\begin{align}
W_U(\varrho)&=\Tr[H\varrho]-\Tr[HU\varrho U^\dagger],\label{eq:extracted_work}\\
\mathcal E(\varrho)&=\max_U W_U(\varrho).
\label{eq:ergotropy_def}
\end{align}
The maximum work obtainable over all unitary operations is known as the ergotropy~\cite{Allahverdyan2004}. The state that minimizes the energy over this set of operations is called the passive state. It is obtained by assigning the eigenvalues of $\varrho$, in descending order, to the energy levels of $H$, in ascending order. For a two-level battery, this means that the larger eigenvalue is assigned to the ground state $\ket{0}$. When the measurement record is available, this rearrangement can be performed separately for each conditional battery state.

This ordering of the eigenvalues is the finite-dimensional expression of passivity~\cite{QBPusz1978,QBLenard1978}. It also makes clear why the energy stored in a battery and the work that can be extracted from it are not necessarily the same. Even when the battery is isolated during discharge, its ergotropy depends on the state and not simply on its energy. Correlations with a charger can further restrict the work available from the reduced battery state, while coherence in the energy basis can also contribute to ergotropy~\cite{QBAndolina2019,QBFrancica2020}. In our protocol, the charging phases are randomized, so the conditional battery states are diagonal in the energy basis. The ergotropy is therefore determined entirely by the ordering of the two energy-level populations.

\section{Battery and measurement protocol}
\label{sec:model}

\subsection{Battery, charger and spectators}

We use a superconducting transmon as our quantum battery. The reduced sensitivity of transmons to charge noise, together with their finite anharmonicity, allows us to address the lowest transition~\cite{HW_Blais2004,HW_Koch2007,HW_Schreier2008,HW_Blais2021}. We thus treat the transmon as a two-level system and implement the preparation and charging operations through rotations within its computational subspace.

We take the ground-state energy of the battery $B$ to be zero, such that its Hamiltonian is $H_B=\hbar\omega\ketbra{1}{1}$. Throughout this work, we describe the battery state in terms of its Bloch vector $\rvec$, with the ground state at the north pole and $r_z=\varrho_{00}-\varrho_{11}$. The density matrix and the corresponding stored energy are given by
\begin{equation}
\varrho_B=\tfrac12\big(\id+\rvec\cdot\vec\sigma\big),
\qquad
\langle H_B\rangle=\tfrac{\hbar\omega}{2}(1-r_z).
\label{eq:bloch}
\end{equation}

Our aim is to learn about the occupation of the battery by looking at its surroundings. To this end, we use the four nearest-neighbour transmons as spectators, labelled by $j=1,\ldots,4$, and make use of their naturally occurring residual $ZZ$ coupling to the battery. During the idle period, the interaction Hamiltonian reads
\begin{equation}
H_{ZZ}/\hbar=\sum_{j=1}^{4}2\pi\zeta_j\,\hat n_B\hat n_j,
\qquad
\hat n_B=\ketbra{1}{1}_B,\quad
\hat n_j=\ketbra{1}{1}_j,
\label{eq:HZZ}
\end{equation}
where $\zeta_j$ is the signed frequency shift in cycles per unit time and the Hamiltonian is written in the individual rotating frames of the transmons.

In addition to this interaction, we consider independent local Markovian relaxation to the ground state and pure dephasing for each qubit~\cite{Lindblad1976Generator,Gorini1976Semigroups}. We assume independent detector errors and prepare the spectators in a fresh product state at the beginning of each sensing step. The values of $\zeta_j$ are obtained independently from the Ramsey calibrations described in Sec.~\ref{sec:implementation}. We neglect residual exchange interactions, an approximation that could be tested separately through population-transfer measurements.

In superconducting processors, residual $ZZ$ coupling is commonly considered an unwanted source of coherent error~\cite{Mundada2019,HW_Blais2021}. Considerable effort has therefore been devoted to understanding spectator-dependent phase errors and suppressing unwanted interactions through qubit and coupler design~\cite{HW_Krinner2020,HW_Cai2021,HW_Ku2020,HW_Sung2021}. Rather than suppressing this coupling, we use it to learn about the battery. The idea is to perform a Ramsey measurement on each spectator, converting its occupation-dependent frequency shift into a measurable phase~\cite{HW_Ramsey1950,HW_Cai2021,HW_Sung2021}. If the battery relaxes during the idle period, the accumulated phase depends on how long it has spent in its excited state. A similar mechanism has been studied in the context of qubit dephasing induced by spectator relaxation~\cite{HW_Jurcevic2022}. In our case, the roles are reversed: it is the relaxation of the battery that affects the phases of all four spectators. As we will see below, this common relaxation event can introduce correlations between their measurement outcomes.

\begin{figure*}[t]
\centering
\definecolor{qprep}{HTML}{FFE2BF}
\definecolor{qinteract}{HTML}{F2CEE9}
\definecolor{qmeter}{HTML}{C9EDF7}
\definecolor{qfeedback}{HTML}{F7CEE1}
\definecolor{qspectator}{HTML}{D5EFDE}
\definecolor{qred}{HTML}{A73235}
\definecolor{qrecord}{HTML}{573E85}
\raisebox{-0.0pt}[179.25238pt][0.0pt]{%
  \makebox[486.54208pt][l]{\includegraphics[trim=4bp 4bp 4bp 4bp]{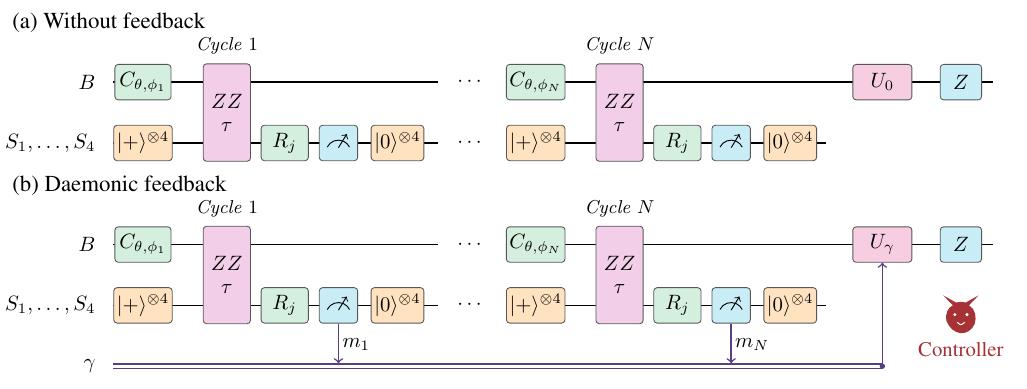}}%
}
\caption{Circuits for work extraction without and with feedback. In each cycle \(k\), the battery \(B\) is driven by the charging pulse \(C_{\theta,\phi_k}\), after which the four spectators \(S_1,\ldots,S_4\) are prepared in \(\ket{+}\). All five qubits then evolve freely for a time \(\tau\), during which the residual \(ZZ\) coupling encodes information about the battery occupation in the spectator phases. Each spectator is subsequently rotated by \(R_j\) and measured in the equatorial basis \(M_{\alpha_j}\), before being reset. (a) Without feedback, the battery is discharged using a fixed unitary \(U_0\). (b) With feedback, a classical controller stores the four measurement outcomes \(m_k\) in the record \(\gamma\) (double line) and uses this record to select the extraction unitary \(U_\gamma\), as illustrated in Fig.~\ref{fig:decoder}. In the physical one-step experiment, the fixed extraction operation is \(\id\), while feedback selects between \(X\) and \(\id\). The extraction pulse is applied immediately after the spectator measurements, followed by a measurement of the battery in the \(Z\) basis, without an intervening spectator reset. In the repeated-cycle experiment, the spectators are reset between successive cycles, and the final battery population is measured in the \(Z\) basis to estimate the work extracted by the selected operation.}
\label{fig:phoenix-protocol}
\end{figure*}

Figure~\ref{fig:phoenix-chip} shows the region of the processor chosen for this purpose, while the two extraction protocols are illustrated in Fig.~\ref{fig:phoenix-protocol}. In both protocols, the battery undergoes the same $N$ charging and sensing cycles. The only difference is whether or not we use the information collected from the spectators to choose the final extraction unitary.

At the beginning of cycle $k$, we charge the battery by applying a rotation of angle $\theta$ and phase $\phi_k$,
\begin{equation}
C_{\theta,\phi_k}
=
\exp\!\Big[-\tfrac{i\theta}{2}
\big(\cos\phi_k X+\sin\phi_k Y\big)\Big].
\label{eq:kick}
\end{equation}
We denote the sum of the charging-pulse angles by $\Theta=N\theta$. Throughout this work, we distinguish between two charging settings: coherent charging with a fixed phase, $\phi_k=0$, and charging with phases drawn independently from a uniform distribution and unknown to the controller. As discussed below, this distinction is important because it determines whether the conditional battery state can retain coherence in the energy basis.

Following the charging pulse, we prepare the four spectators in $\ket{+}$ and let them interact with the battery for an idle time $\tau$. The spectators acquire phases according to Eq.~\eqref{eq:HZZ}, while all five qubits are subject to their respective $T_1$ and $T_2$ processes. To read out the information encoded in these phases, we measure each spectator $j$ in the equatorial basis
\begin{equation}
\ket{\pm_{\alpha_j}}
=
\frac{\ket{0}\pm e^{i\alpha_j}\ket{1}}{\sqrt{2}}.
\end{equation}
We denote the measurement outcome by $s_{j,k}=\pm1$ and collect the four spectator outcomes of cycle $k$ in $m_k=(s_{1,k},\ldots,s_{4,k})$. The spectators are then reset so that they can be used again in the subsequent cycle~\cite{HW_Corcoles2021}. In our model, we treat the measurement outcome assignment as instantaneous and account for the duration of readout and reset through an additional interval $T_{\rm RO}$ of local battery evolution.

After $N$ cycles, we have collected a $4N$-bit measurement record $\gamma=(m_1,\ldots,m_N)$. In the daemonic protocol, we use this record to select the extraction unitary $U_\gamma$, while in the absence of feedback we apply a fixed unitary $U_0$. In both cases, the extracted work is evaluated with respect to the bare battery Hamiltonian $H_B$. In the model, the spectators are in their ground states at the extraction stage, and hence the interaction energy associated with the residual $ZZ$ coupling vanishes.

\subsection{Measurement via \texorpdfstring{$ZZ$}{ZZ} coupling}

We first consider the sensing process in the absence of decoherence to establish how the battery occupation is encoded in the spectator states. If the battery starts in an energy eigenstate $\ket{b}$, with $b\in\{0,1\}$, the $ZZ$ interaction leaves the battery unchanged while imprinting a phase on spectator $j$. Starting from $\ket{+}$, the spectator evolves into
$(\ket{0}+e^{-ib\varphi_j}\ket{1})/\sqrt{2}$, where
$\varphi_j=2\pi\zeta_j\tau$. Measuring the spectator in the basis defined in Sec.~\ref{sec:model} then produces an outcome that depends on the battery occupation. The corresponding Kraus operator acting on the battery is (Appendix~\ref{app:kraus})
\begin{equation}
K^{(j)}_{s}=\tfrac12\begin{pmatrix}1+s\,e^{-i\alpha_j}&0\\0&1+s\,e^{-i(\alpha_j+\varphi_j)}\end{pmatrix},
\label{eq:kraus}
\end{equation}
where $s=\pm1$ labels the measurement outcome. These operators satisfy
$\sum_{s=\pm}K^{(j)\dagger}_sK^{(j)}_s=\id$, and for a measurement record $m=(s_1,\ldots,s_4)$ the joint Kraus operator is
$K_m=\prod_jK^{(j)}_{s_j}$. Since every factor is diagonal in the battery energy basis, $[K_m,H_B]=0$. Thus, in the ideal case, the measurement does not change the battery occupation and is quantum nondemolition (QND)~\cite{HW_Braginsky1996} with respect to its energy. In the presence of dissipation, the occupation can nevertheless change through intrinsic relaxation.

The information about the battery is contained in the probabilities of the spectator outcomes. For an initial battery eigenstate $\ket{b}$, the probability of obtaining outcome $s$ from spectator $j$ is
\begin{equation}
P(s\,|\,b)=\tfrac12\big[1+s\cos(\alpha_j+b\varphi_j)\big].
\label{eq:likelihood}
\end{equation}
We choose the measurement angle to maximize the distinguishability between the two possible battery occupations, quantified by $|P(+|0)-P(+|1)|$. This gives
$\alpha_j^\star=\pi/2-\varphi_j/2$, for which the likelihood takes the form
\begin{equation}
P(s\,|\,b)=\tfrac12\big[1+s(-1)^bc_j\big],
\qquad
c_j=\sin(\pi\zeta_j\tau).
\label{eq:contrast}
\end{equation}
The signed contrast $c_j$ therefore quantifies how much information an ideal Ramsey measurement of spectator $j$ provides about the battery occupation.

In the experiment, several effects reduce this contrast. The spectator Ramsey visibility decays during the idle according to its coherence time $T_2^{(j)}$, while readout errors further reduce the contrast available to the controller. Writing $e_{01}=P(\text{read }1|0)$ and $e_{10}=P(\text{read }0|1)$ for the binary assignment errors, we must also account for the possibility that the battery relaxes during the sensing interval. A battery initially in $\ket{1}$ may decay to $\ket{0}$ before the end of the idle, so the spectator accumulates the occupation-dependent phase for only part of the interval. Averaging over the possible decay times gives the marginal contrast, conditioned on the battery state at the beginning of the idle. To first order in $\tau/T_1^B$, this is (Appendix~\ref{app:contrast})
\begin{equation}
\begin{aligned}
c_j^{\rm marg}&=\eta_j(1-e_{01}-e_{10})c_j\!
 \left(1-\frac{\tau}{2T_1^B}\right)
\\&\quad+O\!\left[(\tau/T_1^B)^2\right],
\end{aligned}
\label{eq:contrast_noisy}
\end{equation}
where $\eta_j=e^{-\tau/T_2^{(j)}}$. This expression describes the response of an individual spectator. It does not, by itself, capture the correlations between the four measurement outcomes arising from their interaction with the same battery. Section~\ref{sec:classical} derives the corresponding joint probabilities, including the possible battery transitions, for charging with randomized phases.

It is useful to distinguish the QND character of the measurement from its effect on the battery coherence. QND measurements preserve the measured observable, but they do not necessarily leave the state unchanged~\cite{WisemanMilburn2009}. This distinction is well established in quantum measurement theory~\cite{HW_Braginsky1996}. In dispersive circuit-QED readout, for example, the detector can distinguish the qubit states, while the information acquired by the detector leads to dephasing when the measurement outcome is discarded~\cite{HW_Gambetta2006,HW_Walter2017}. Coupling to a detuned neighbouring qubit can also influence the measurement assignment statistics~\cite{HW_Khezri2015}. We therefore account explicitly for spectator readout and classical assignment errors. Calibration and correction of such errors have been developed for multiqubit readout~\cite{HW_Bravyi2021,HW_Nation2021}. For the final battery measurement, the corresponding correction reduces to inversion of the calibrated binary response.

The same $ZZ$ interaction that provides information about the battery also affects its coherence. To see this, consider the ideal measurement process when the spectator outcome is discarded. The resulting map leaves the battery populations unchanged but multiplies its off-diagonal element $\varrho_{01}$ by
$\kappa_j=(1+e^{i\varphi_j})/2$. As derived in Appendix~\ref{app:backaction},
\begin{equation}
|\kappa_j|=\left|\cos\!\big(\tfrac{\varphi_j}{2}\big)\right|,
\qquad
c_j^2+|\kappa_j|^2=1 .
\label{eq:infodist}
\end{equation}
This relation makes the information--coherence trade-off explicit: increasing the ideal measurement contrast comes at the expense of the coherence retained by the battery when the outcome is ignored. For four independent spectators, the corresponding coherence multiplier is $\prod_j\kappa_j$. Readout errors reduce the contrast available to the controller, but do not undo the back-action already produced by the interaction. As a result, the measurement basis that maximizes the information obtained in a single Ramsey measurement need not be the one that maximizes the extractable work. The latter also depends on the battery prior, as we discuss in Sec.~\ref{sec:viability}.

\section{Daemonic ergotropy and conditional work extraction}
\label{sec:daemonic}

Rather than using measurements only to characterize a quantum system at the end of an experiment, one can use the information acquired during its evolution to decide which operation to apply next. This idea has been widely explored in the context of continuous measurement and feedback, particularly through homodyne detection and quantum state estimation~\cite{FBWiseman1993,FBDoherty1999,WisemanMilburn2009,FBAlbarelli2024}. In superconducting circuits, weak dispersive measurements and fluorescence detection have enabled the observation of individual quantum trajectories~\cite{FBMurch2013,FBCampagne2016}, the simultaneous monitoring of relaxation and dephasing~\cite{FBFicheux2018}, and even the reversal of a quantum jump in progress~\cite{FBMinev2019}. Access to these trajectories also allows us to study the energy and entropy balance along individual realizations of the dynamics~\cite{FBManzano2022,FBLandi2022}. In our protocol, the monitoring is discrete: we collect four spectator outcomes at the end of each sensing cycle and use the acquired information at the extraction stage.

Let us first see how the information collected from the spectators enters the description of the battery. Given a measurement record $\gamma$ with nonzero probability, we write the conditional state of the battery as
\begin{equation}
\varrho_\gamma=\frac{\mathcal K_\gamma(\varrho_0)}{P(\gamma)},\qquad
\mathcal K_\gamma=\mathcal M_{m_N}\circ\cdots\circ\mathcal M_{m_1},
\label{eq:conditional}
\end{equation}
where $\varrho_0$ is the initial battery state and $\mathcal M_{m_k}$ describes one charging and sensing cycle conditioned on the four-bit outcome $m_k$. Following the protocol introduced in the previous section, we divide each cycle into three successive operations. We first charge the battery through the channel
$\mathcal C(\varrho)=\mathbb E_\phi[C_{\theta,\phi}\varrho C_{\theta,\phi}^\dagger]$,
where the average is taken over the charging phases unknown to the controller. We then introduce the sensing instrument $\mathcal K_m$, which accounts for the evolution during the idle, the spectator measurement and the associated assignment errors. In the ideal case, the action of this instrument reduces to $K_m\varrho K_m^\dagger$~\cite{DaviesLewis1970,Kraus1971Operations}. Finally, the channel $\mathcal D$ describes the evolution of the battery during the readout and reset interval $T_{\rm RO}$, independently of the measurement outcome. The complete map for each cycle is thus
$\mathcal M_m=\mathcal D\circ\mathcal K_m\circ\mathcal C$.
The probability of obtaining a particular record is given by the trace of the corresponding unnormalized state,
\begin{equation}
P(\gamma)=\Tr\mathcal K_\gamma(\varrho_0).
\end{equation}

The advantage of having access to the measurement record is that we no longer need to apply the same extraction unitary in every realization of the experiment. Instead, we can choose the operation that extracts the maximum work from each conditional state. Averaging this work over all possible measurement records gives the daemonic ergotropy~\cite{Francica2017},
\begin{align}
\mathcal E_{\rm D}
&=\sum_\gamma P(\gamma)\,\mathcal E(\varrho_\gamma)\notag\\
&=\frac{\hbar\omega}{2}\sum_\gamma P(\gamma)
\big(|\rvec_\gamma|-r_{z,\gamma}\big).
\label{eq:WD}
\end{align}
In the second line, we have used the ergotropy of a two-level system,
$\mathcal E(\varrho)=\tfrac{\hbar\omega}{2}(|\rvec|-r_z)$,
whose derivation is given in Appendix~\ref{app:ergotropy}. Without access to the record, we can only optimize the extraction unitary with respect to the unconditional battery state
$\bar\varrho=\sum_\gamma P(\gamma)\varrho_\gamma$,
and the maximum extractable work is then $\mathcal E(\bar\varrho)$. Although the mean stored energy is the same in these two cases, the work that can be recovered from it is not necessarily the same. In fact, the linearity of the mean energy and the concavity of the passive energy, $\tfrac{\hbar\omega}{2}(1-|\rvec|)$, imply that ergotropy is convex. We therefore quantify the additional work made accessible by the measurement record through the daemonic gain,
\begin{equation}
G\equiv\mathcal E_{\rm D}-\mathcal E(\bar\varrho)\geq0.
\end{equation}

In practice, the controller may not implement the optimal unitary for every possible measurement record. It is therefore useful to distinguish the daemonic ergotropy from the work extracted using a given family of operations $\{U_\gamma\}$. The latter is given by
\begin{equation}
\overline W(\{U_\gamma\})
=\sum_\gamma P(\gamma)W_{U_\gamma}(\varrho_\gamma)
\leq\mathcal E_{\rm D}.
\label{eq:policy_work}
\end{equation}
As in our previous work~\cite{Elyasi2025}, we use this quantity to assess how much of the daemonic ergotropy can be recovered with the feedback operations implemented in the experiment.

We now turn to the choice of the extraction unitary itself. Geometrically, extracting the maximum work amounts to rotating the conditional Bloch vector towards the ground-state pole without changing its length. Denoting its polar and azimuthal angles by $\beta_\gamma$ and $\alpha_\gamma$, respectively, we can choose
\begin{equation}
U^\star_\gamma=R_y(-\beta_\gamma)\,R_z(-\alpha_\gamma).
\label{eq:Uopt}
\end{equation}
Any additional rotation about the $z$ axis leaves the extracted work unchanged, since $[R_z,H_B]=0$. Notice that the choice of unitary depends not only on the population imbalance but also on the amplitude and phase of the battery coherence. In particular, the sensing interaction itself contributes to the azimuthal angle of the conditional Bloch vector. For an ideal spectator outcome $m$, the Kraus operator in Eq.~\eqref{eq:kraus} introduces a relative phase
$\arg K_m(1,1)-\arg K_m(0,0)$
between the battery amplitudes, whenever both diagonal elements are nonzero.

If the conditional Bloch vector vanishes, no work can be extracted, irrespective of the unitary applied to the battery. Otherwise, an error $\delta$ in estimating its azimuthal angle leads to a loss of extractable work given by (Appendix~\ref{app:ergotropy})
\begin{equation}
\Delta W=\frac{\hbar\omega}{2}\,|\rvec_\gamma|
\sin^2\beta_\gamma\,(1-\cos\delta).
\label{eq:azimuth_loss}
\end{equation}
In general, knowing the battery occupation is therefore not sufficient to determine the optimal extraction unitary. A particularly interesting situation arises when we start from the ground state and charge the battery with independent, uniformly distributed phases that are unknown to the controller. As we show in the following section, the conditional battery states remain diagonal in the energy basis. The problem of finding the optimal extraction unitary then reduces to deciding which energy level is more populated. If the excited state is more populated, we flip the battery to extract work; otherwise, we leave it unchanged.

\section{Conditional population dynamics}
\label{sec:classical}

The conditional dynamics become considerably simpler when the charging phases are randomized. A charging pulse with a fixed phase can create coherence even when the battery initially occupies a state diagonal in the energy basis. Here, however, we take the phases to be independently sampled and unknown to the controller. Since each new phase is independent of the battery state, the previous measurement record and the noise, we can average over it at every charging step. This allows us to describe the conditional battery state entirely in terms of its populations, irrespective of the number of sensing cycles.

\begin{lemma}[Diagonal invariance]
\label{lem:diag}
Let the battery start in $\ket{0}$ and let the charging phases be independent and uniformly distributed. Then, for every measurement record of nonzero probability, the conditional battery state remains diagonal:
\begin{equation}
\varrho_\gamma=\operatorname{diag}(1-p_\gamma,\,p_\gamma),
\qquad P(\gamma)>0.
\end{equation}
\end{lemma}

The reason for this invariance is that an energy eigenstate changes its occupation under a charging pulse with probability $q=\sin^2(\theta/2)$, independently of the pulse phase. The population--coherence terms generated by the pulse are proportional to $e^{\pm i\phi}$ and therefore vanish when averaged over the unknown phase. The subsequent sensing and relaxation steps preserve diagonality in the battery basis, as follows from the two spectator blocks derived in Appendix~\ref{app:diag}. These properties establish the result by induction, starting from the ground state. More generally, for a diagonal input it is sufficient that each charging phase be independent of the state before the pulse, conditioned on the preceding measurement record, and that its conditional mean satisfy $\mathbb E[e^{i\phi}]=0$. This also includes independent choices between two phases separated by $\pi$, with equal probabilities.

The resulting conditional population dynamics can be described by a two-state hidden Markov model. We denote the battery occupation at the end of cycle $k$, including the subsequent readout interval, by $b_k\in\{0,1\}$. Each cycle is characterized by the joint transition and measurement probability
\begin{equation}
A_m(b'|b)=P(m,b'|b),
\end{equation}
which gives both the spectator outcome $m$ and the final battery occupation $b'$, conditioned on the initial occupation $b$. Keeping these two events together is important because a battery relaxation event during sensing affects not only the final occupation but also the phases accumulated by all four spectators. The resulting measurement outcomes are therefore correlated, even though the spectators undergo independent local dynamics when conditioned on the battery evolution. This description follows from the Hamiltonian in Eq.~\eqref{eq:HZZ}, independent local Markovian noise, spectator reset and relaxation during readout, as specified in Sec.~\ref{sec:model}.

To construct the joint probability, we consider the time $u$ for which the battery remains excited during the sensing idle. For a given $u$, the four spectators evolve independently, and their readout probabilities can be multiplied. Including the detector assignment errors, the likelihood of obtaining the complete outcome $m=(s_1,\ldots,s_4)$ is
\begin{align}
L_m(u)&=\prod_{j=1}^4\tfrac12\big[1+s_j B_j(u)\big],\notag\\
B_j(u)&=e_{10,j}-e_{01,j}\notag\\
&\quad +(1-e_{01,j}-e_{10,j})\eta_j
\cos(\alpha_j+2\pi\zeta_j u),
\label{eq:readout_bias}
\end{align}
where $\eta_j=e^{-\tau/T_2^{(j)}}$, and $e_{01,j}$ and $e_{10,j}$ are the assignment errors of spectator $j$. If the battery starts the sensing interval in $\ket{0}$, it remains in that state and $u=0$. If it starts in $\ket{1}$, it either remains excited throughout the idle, with probability $e^{-\nu\tau}$, or relaxes at a time $t<\tau$ with probability density $\nu e^{-\nu t}$, where $\nu=1/T_1^B$. In the latter case, the spectators accumulate a phase corresponding to an excited-state duration $u=t$. Averaging the joint likelihood over these possibilities gives the sensing matrix
\begin{equation}
\begin{aligned}
S_m&=\begin{pmatrix}
L_m(0) & \displaystyle\int_0^\tau \nu e^{-\nu t}L_m(t)\,dt\\
0 & e^{-\nu\tau}L_m(\tau)
\end{pmatrix}.
\end{aligned}
\end{equation}
The full cycle also includes the charging pulse before sensing and the additional battery relaxation during the readout interval. Combining these operations gives
\begin{align}
A_m&=\Gamma_{\rm RO} S_m T_q,
\label{eq:HMM}\\
T_q&=\begin{pmatrix}1-q&q\\q&1-q\end{pmatrix},\notag\\
\Gamma_{\rm RO}&=\begin{pmatrix}1&1-r\\0&r\end{pmatrix},
\qquad r=e^{-\nu T_{\rm RO}}.\notag
\end{align}
Here, the spectator outcome is determined during the sensing interval, before the additional relaxation described by $\Gamma_{\rm RO}$ takes place. The integral in $S_m$ involves the product of all four spectator likelihoods because the same unknown relaxation time determines the phase accumulated by every spectator. Thus, even with independent detector errors, the joint outcome distribution cannot in general be obtained by multiplying four independently averaged marginal likelihoods.

Summing over all possible spectator outcomes removes the conditioning on the measurement record and recovers the unconditional battery transition,
\begin{equation}
\sum_m A_m=\Gamma T_q,
\end{equation}
where $\Gamma$ has the same form as $\Gamma_{\rm RO}$ but with the full survival probability
$R=e^{-\nu(\tau+T_{\rm RO})}$. Hence, the probability of an initially excited battery relaxing during the complete sensing and readout interval is $\gamma_\downarrow=1-R$. The unconditional excited-state population consequently evolves according to
\begin{equation}
p_k^{\rm uncond}
=R\big[q+(1-2q)p_{k-1}^{\rm uncond}\big].
\end{equation}
Starting from the ground state, the mean final excitation after $N$ cycles is therefore
\begin{equation}
\pbar=Rq\sum_{k=0}^{N-1}\big[R(1-2q)\big]^k .
\label{eq:mean_population}
\end{equation}
This expression provides an independent check of the normalization and consistency of the conditional dynamics.

We now use the joint transition probabilities to infer the battery occupation from the spectator record. Starting from the ground state, the Bayesian filter~\cite{BaumPetrie1966,Rabiner1989,Elliott1995HMM} is initialized with
$\pi_0=(1,0)^T$. After observing outcome $m_k$, the corresponding matrix $A_{m_k}$ updates the unnormalized population vector according to
$\pi_k=A_{m_k}\pi_{k-1}$. The normalization factor $\mathbf 1^T\pi_N$ gives the probability of the complete record $\gamma$. The ratio of the two components defines the log-odds
$\ell_k=\ln[(\pi_k)_1/(\pi_k)_0]$, which can be updated recursively as
\begin{equation}
\ell_k=
\ln\frac{(A_{m_k})_{10}+(A_{m_k})_{11}e^{\ell_{k-1}}}
{(A_{m_k})_{00}+(A_{m_k})_{01}e^{\ell_{k-1}}}.
\label{eq:logodds}
\end{equation}
After the final cycle, the posterior probability that the battery is excited is
\begin{equation}
p_\gamma=\frac{(\pi_N)_1}{\mathbf 1^T\pi_N}.
\end{equation}
At the limiting cases $p=0$ and $p=1$, the population vector can be propagated directly rather than using the log-odds. When relaxation during sensing is negligible and the assignment errors are symmetric, the recursion simplifies to a sum of signed log-likelihood increments, followed by the effect of relaxation during readout, as derived in Appendix~\ref{app:filter}.

The Bayesian filter reduces the complete measurement record to a single quantity, $p_\gamma$, which is sufficient to determine the optimal extraction operation. Since the conditional Bloch vector is
$\rvec_\gamma=(0,0,1-2p_\gamma)$, the ergotropy of the battery becomes
\begin{equation}
\mathcal E(\varrho_\gamma)
=\hbar\omega\max(0,2p_\gamma-1),
\qquad
U^\star_\gamma=
\begin{cases}
X,&\ell_N>0,\\
\id,&\ell_N\leq0.
\end{cases}
\label{eq:MAP}
\end{equation}
An $X$ gate extracts one energy gap when the excited state is more likely than the ground state, whereas applying the identity leaves the battery unchanged. At $p_\gamma=1/2$, both choices give zero average work, and we choose the identity. The resulting feedback rule is therefore a maximum a posteriori (MAP) decision on the final battery occupation~\cite{Helstrom1976}.

\begin{figure*}[t]
\centering
\definecolor{qmeter}{HTML}{C9EDF7}
\definecolor{qfeedback}{HTML}{F7CEE1}
\definecolor{qred}{HTML}{A73235}
\definecolor{qrecord}{HTML}{573E85}
\raisebox{-0.0pt}[110.39677pt][0.0pt]{%
  \makebox[486.54208pt][l]{\includegraphics[trim=4bp 4bp 4bp 4bp]{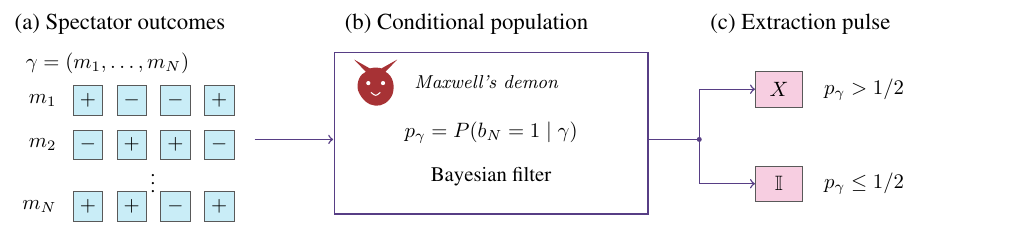}}%
}
\caption{From spectator outcomes to the extraction unitary. (a) The four spectator measurements in each cycle give an outcome $m_k=(s_{1,k},\ldots,s_{4,k})$. The signs show an example of the recorded outcomes. (b) The classical controller, shown by the red demon, applies the Bayesian filter in Eq.~\eqref{eq:logodds} to the record $\gamma$ and obtains the final excitation probability $p_\gamma$. (c) For independent, uniformly distributed charging phases the conditional battery state is diagonal. An $X$ gate extracts $\hbar\omega$ from $\ket1$ and supplies the same energy to $\ket0$. It therefore extracts positive average work at $p_\gamma>1/2$, while the identity is used at $p_\gamma\leq1/2$. In the repeated-cycle experiment the extraction decision uses the recent outcomes specified in Sec.~\ref{sec:numerics}.}
\label{fig:decoder}
\end{figure*}

Figure~\ref{fig:decoder} illustrates this procedure. The four spectator outcomes collected in each cycle form the complete record $\gamma$, which is processed by the Bayesian filter to obtain $p_\gamma$. The controller then uses this posterior probability to choose between the two extraction operations in Eq.~\eqref{eq:MAP}.

\section{Daemonic gain and mutual information}
\label{sec:viability}

The Bayesian decision rule established in the previous section provides a direct connection between the information acquired by the spectators and the work extracted from the battery. If the final battery occupation were known exactly, the controller could always choose the appropriate extraction operation. An incorrect estimate costs one energy gap, $\hbar\omega$, either by failing to extract energy from an excited battery or by applying a flip to a battery in its ground state. The additional work made available by the measurement record is therefore directly related to the probability of making an incorrect decision.

\begin{theorem}[Daemonic gain and Bayes error]
\label{thm:gain}
Let $\pbar=P(b_N=1)$. Under the conditions of Lemma~\ref{lem:diag},
\begin{equation}
\mathcal E_{\rm D}=\hbar\omega\big(\pbar-\Perr\big),
\qquad
\Perr=\E_\gamma\min(p_\gamma,1-p_\gamma),
\label{eq:theorem}
\end{equation}
where $\Perr$ is the minimum probability of incorrectly inferring the final battery occupation $b_N$ from the record $\gamma$. After the optimal extraction operation, the mean excited-state population is precisely $\Perr$. The corresponding daemonic gain is
\begin{equation}
G=\mathcal E_{\rm D}-\mathcal E(\bar\varrho)
=\hbar\omega\big[\min(\pbar,1-\pbar)-\Perr\big]
\geq0 .
\label{eq:gain}
\end{equation}
\end{theorem}

The result follows from $\max(0,2p-1)=p-\min(p,1-p)$ and $\E_\gamma p_\gamma=\pbar$, as derived in Appendix~\ref{app:theorem}. It gives a simple interpretation of the daemonic gain: the measurement record makes a fraction of the stored energy accessible that would otherwise remain unavailable when extracting work from the unconditional state. With perfect information, the entire stored energy $\hbar\omega\pbar$ can be extracted. Conversely, if the record carries no information about the final occupation, the Bayes error remains $\Perr=\min(\pbar,1-\pbar)$ and there is no daemonic gain.

To isolate the contribution of the measurement record, we also consider a reference evolution in which the spectators remain in $\ket{0}$. The charging pulses, elapsed times and battery relaxation rates are identical in both cases. Since the $ZZ$ interaction commutes with the battery occupation, the unconditional population dynamics are governed by the same transition matrix $\Gamma T_q$, whether or not the spectators participate in the sensing process. Under randomized charging phases, both final battery states are diagonal and consequently have the same unconditional ergotropy. Keeping the elapsed time fixed is important because it also fixes the battery survival probability. Thus, $G$ quantifies the additional work available from retaining the measurement record, rather than an increase in the energy stored during sensing.

The expression in Eq.~\eqref{eq:gain} also tells us when the record can actually change the extraction decision. Writing $x_+=\max(x,0)$, we obtain
\begin{equation}
\frac{G}{\hbar\omega}=
\begin{cases}
2\E[(p_\gamma-1/2)_+], & \pbar\leq1/2,\\[2mm]
2\E[(1/2-p_\gamma)_+], & \pbar\geq1/2.
\end{cases}
\end{equation}
A strict gain therefore requires measurement outcomes of nonzero probability that move the posterior population across the decision threshold $p_\gamma=1/2$. For an unbiased prior, $\pbar=1/2$, any nonzero mutual information about the final occupation produces a strict gain. For a biased prior, however, the record can contain information without changing the optimal extraction operation: if all possible posteriors remain on the same side of $1/2$, the controller makes the same decision for every record and $G$ remains zero.

We can determine whether such a threshold crossing is possible without enumerating the complete set of measurement records. For a single four-bit outcome $m$, the posterior population obtained from a prior $p$ is
\begin{equation}
f_m(p)=
\frac{[A_m(1-p,p)^T]_1}
{\mathbf 1^T A_m(1-p,p)^T}.
\label{eq:fractional}
\end{equation}
The derivative of this fractional-linear map has the sign of $\det A_m$. Consequently, the minimum and maximum reachable posterior populations can be propagated by evaluating each map at the two endpoints of the previous interval. Starting from $p_0=0$, we apply all 16 possible spectator outcomes at each cycle, retaining only reachable endpoints. If one column of $A_m$ vanishes, the map is constant on its domain and the remaining endpoint determines the update whenever the outcome is reachable. If both columns vanish, the outcome is unreachable. This procedure requires only $O(16N)$ updates, and a strict daemonic gain occurs precisely when the final reachable posterior populations lie on opposite sides of $1/2$.

The connection with Bayesian error also allows us to bound the work gain using the mutual information between the final occupation and the measurement record. In particular, we have the following result.

\begin{proposition}[Information bound on work gain]
\label{prop:info}
Let $I=I(b_N;\gamma)$ be the mutual information in bits, and let $h_2^{-1}$ denote the inverse binary entropy restricted to $[0,1/2]$. Then
\begin{align}
\frac{G}{\hbar\omega}
&\leq \min(\pbar,1-\pbar)-\delta_I,
&
\delta_I&=h_2^{-1}\!\left(h_2(\pbar)-I\right),
\label{eq:entropy_bound}
\end{align}
and
\begin{equation}
\frac{G}{\hbar\omega}\leq\sqrt{\frac{I\ln 2}{2}}.
\end{equation}
\end{proposition}

The first bound follows from the binary entropy--error relation~\cite{Fano1961Transmission,FederMerhav1994,HoVerdu2010}. It is the tightest bound that can be obtained from the prior population and mutual information alone. The second follows from Pinsker's inequality~\cite{CoverThomas2006} and becomes tight to leading order for a weak symmetric sensor and an unbiased battery. Both bounds are derived in Appendix~\ref{app:infobound}. They make explicit that the information acquired by the spectators places an upper limit on the additional work that feedback can recover.

It is also useful to ask how much of this information is contained in the most recent measurement alone. We therefore consider a controller that has access only to the last four-bit outcome $m_N$, rather than the complete record. The optimal gain attainable with this shorter record is
\begin{equation}
\frac{G_{\rm last}}{\hbar\omega}
=\min(\pbar,1-\pbar)
-\sum_m\min\{P(m,0),P(m,1)\}
\leq\frac{G}{\hbar\omega},
\label{eq:last_gain}
\end{equation}
where the joint probability of the last outcome and the final battery occupation is
\begin{equation}
P(m,b')=[A_m(\Gamma T_q)^{N-1}\pi_0]_{b'}.
\end{equation}
For $\pbar\leq1/2$, the last measurement provides a work advantage if at least one outcome satisfies $P(m,1)>P(m,0)$, making a flip preferable to the unconditional identity operation. This criterion also accounts for relaxation during the final sensing interval.

Using only the last outcome amounts to coarse-graining the complete record. A controller with access to all previous outcomes can always reproduce a decision based on $m_N$ alone~\cite{Blackwell1953Comparisons}. The inequality in Eq.~\eqref{eq:last_gain} therefore follows from the additional information available in the full record. It also allows us to identify explicitly when the spectator contrasts are sufficient to change the extraction decision. In the absence of battery decay during the final sensing and readout interval, and for a prior $0<\pbar\leq1/2$, the most favorable outcome for applying a flip produces a gain when
\begin{equation}
\sum_j\ln\frac{1+|c_j|}{1-|c_j|}
>
\ln\frac{1-\pbar}{\pbar}.
\label{eq:threshold}
\end{equation}
For a single spectator measured along this symmetric readout axis, with $0\leq c\leq1$, the gain reduces to
\begin{equation}
G_1=\frac{\hbar\omega}{2}
\max[0,c-(1-2\pbar)]
\end{equation}
(Appendix~\ref{app:threshold}). This threshold illustrates the interplay between the sensing contrast and the initial battery population: a stronger measurement is required when the prior more strongly favors the ground state.

The readout axis itself can also be chosen to maximize the work gain, rather than simply the measurement contrast. For a single ideal spectator, let $p$ denote the battery excitation probability immediately before sensing and let $G_{\rm opt}$ be the gain after optimizing the measurement basis. The squared overlap between the two possible spectator states is $1-c^2$. Using the Helstrom discrimination result~\cite{Helstrom1976,Holevo1973Decision}, we obtain
\begin{equation}
\frac{G_{\rm opt}}{\hbar\omega}
=
\frac{
\sqrt{(1-2p)^2+4p(1-p)c^2}
-|1-2p|
}{2}.
\label{eq:helstrom_work}
\end{equation}
The optimal measurement is an equatorial Ramsey readout with an axis that depends on the battery prior. Unlike the prescribed symmetric readout considered in Eq.~\eqref{eq:threshold}, this choice accounts directly for the initial probability of each battery occupation. The gain is strictly positive whenever $0<p<1$ and $c\neq0$.

The benefit of retaining earlier measurements also depends on how much memory the battery occupation carries between cycles. The nontrivial eigenvalue of the unconditional population transition is
\begin{equation}
\lambda_2=(1-2q)(1-\gamma_\downarrow),
\end{equation}
where $\gamma_\downarrow$ is the probability of relaxation during a complete sensing and readout interval. The occupation covariance at lag $n$ is proportional to $\lambda_2^n$, giving a correlation time
\begin{equation}
n_c=-\frac{1}{\ln|\lambda_2|},
\end{equation}
which approaches $1/(2q+\gamma_\downarrow)$ steps for small $q$ and $\gamma_\downarrow$ (Appendix~\ref{app:memory}). When $q=1/2$, the charging pulse completely randomizes the occupation, so the populations before and after the pulse are uncorrelated. More generally, earlier measurements are useful when they can change the extraction decision among histories that share the same last outcome. Conditional Jensen's inequality for $\max(0,2p-1)$ gives the exact condition: the earlier record increases the work when the corresponding positive-probability posteriors lie strictly on both sides of $1/2$.

The reduction to population dynamics relies on the randomized charging phases. For coherent charging, the conditional battery state can retain transverse Bloch components, and the extraction operation must instead be determined from the full conditional Bloch vector, as discussed in Sec.~\ref{sec:daemonic}. If the measurement record is discarded, the ideal sensing interaction multiplies the battery coherence by $\prod_j\kappa_j$, with each factor given by Eq.~\eqref{eq:infodist}. A comparison with the reference evolution must therefore propagate the two unconditional states separately, even when their populations are identical. In the ideal lossless limit, a controllable resonant $\pi$ pulse can itself prepare $\ket{1}$ and saturate the battery capacity.

Indirect measurements can provide information about stored energy while also changing the state from which work is extracted~\cite{FBManzano2018}. Other measurement-based protocols use the energy exchanged during measurement and feedback to drive cooling, heat transport or work cycles~\cite{Elouard2017,FBCampisi2017,FBMohammady2017,FBBuffoni2019}. Experiments have also resolved energy exchanges during measurements that do not commute with the qubit Hamiltonian~\cite{FBLinpeng2024}. Our protocol has a different energy flow: the charging pulse supplies the battery energy, the ideal $ZZ$ sensing interaction preserves its occupation, and the measurement record determines how the stored energy is subsequently extracted.

Finally, the daemonic gain $G$ quantifies the additional work recoverable from the battery, but it does not by itself constitute a complete thermodynamic balance of the demon. The classical record must eventually be erased. For a degenerate memory reset isothermally at temperature $T$, and in the absence of side information, the reversible erasure cost is $k_BT\ln2\,H(\gamma)$, where $H(\gamma)$ is the entropy of the record in bits~\cite{Landauer1961}. This entropy can be smaller than the $4N$-bit record length. A complete accounting must also include the energy and resources associated with spectator measurement, reset and the control operations~\cite{MorroneQND2026,FBSagawa2009}.

\section{Work predicted for the implemented extraction rules}
\label{sec:numerics}

To compare the theoretical predictions with the experiment, we evaluate the work extracted with and without access to the measurement record. In both cases, the battery undergoes the same charging and sensing dynamics, and only the choice of the final extraction operation differs. For the multicycle experiment, we use the joint probabilities in Eq.~\eqref{eq:HMM}, obtained from an independent calibration of the sensing cycle as described in Appendix~\ref{app:hardware-depth}. We denote the calibrated transition matrices by $\widehat A_m$ and their sum by $\widehat A$. After $N$ charging and sensing cycles, the unconditional excitation probability is $\bar p_N=[\widehat A^N\pi_0]_1$, giving a mean stored energy of $E_{\rm pre}^{\rm cal}=\hbar\omega\,\bar p_N$ before extraction. Without access to the measurement record, the optimal extraction operation brings the unconditional state to its passive state, whose energy is $E_{\rm U}^{\rm pas}=\hbar\omega\min(\bar p_N,1-\bar p_N)$.

While the complete measurement history can in principle be used to select the extraction operation, the experimental controller retains only the outcomes of the most recent $d=\min(N,2)$ sensing cycles. To obtain a prediction for the implemented feedback rule, we therefore average over the earlier measurement outcomes and condition the battery state on the retained sequence $\mathbf m=(m_{N-d+1},\ldots,m_N)$. The joint probabilities of observing this sequence and finding the battery in either of its energy eigenstates are given by
\begin{equation}
 \mathbf z_{\mathbf m} =
 \widehat A_{m_N}\cdots\widehat A_{m_{N-d+1}}\widehat A^{N-d}\pi_0 .
 \label{eq:matched-prediction}
\end{equation}
Following the Bayesian decision rule, the controller applies $X$ when $[\mathbf z_{\mathbf m}]_1>[\mathbf z_{\mathbf m}]_0$ and otherwise applies $\id$. In the absence of extraction gate errors, this operation brings each state conditioned on $\mathbf m$ to its passive state. Averaging over all retained outcome sequences gives the final energy after optimal conditional extraction,
\begin{equation}
 E_{\rm C}^{\rm pas}
 =\hbar\omega\sum_{\mathbf m}\min\bigl([\mathbf z_{\mathbf m}]_0,[\mathbf z_{\mathbf m}]_1\bigr).
 \label{eq:matched-passive-energy}
\end{equation}
Note that the components of $\mathbf z_{\mathbf m}$ are joint probabilities, so the probability of observing $\mathbf m$ is already included in the sum. The predicted work for unconditional and conditional extraction is then obtained by subtracting the corresponding passive-state energy from the stored energy,
\begin{equation}
 \mathcal W_j^{\rm id}=E_{\rm pre}^{\rm cal}-E_j^{\rm pas},
 \qquad j=\mathrm U,\mathrm C .
 \label{eq:matched-ideal-work}
\end{equation}
These predictions account for the amount of information available to the experimental controller, whereas the complete-record daemonic ergotropy discussed in Sec.~\ref{sec:daemonic} gives the maximum work attainable when the entire measurement history is retained.

An interesting consequence of retaining a fixed number of measurement outcomes is that increasing the number of cycles does not necessarily lead to a continued increase in the extracted work. The influence of the earlier cycles enters only through the unconditional population at the beginning of the retained sequence. Provided that $\widehat A$ has a unique stationary distribution and its other eigenvalue has modulus smaller than one, $\widehat A^{N-d}\pi_0$ approaches that stationary distribution as the number of cycles increases. It follows from Eq.~\eqref{eq:matched-prediction} that the predicted work for both extraction rules approaches a stationary value. We investigate this behaviour experimentally by comparing the extracted work over the longest circuits executed on the processor. Appendix~\ref{app:asymptotic-work} provides the corresponding bounds when the controller has access to the complete measurement record.

To evaluate the work attainable with the full record, we define $v_j(p)$ as the ideal extractable work, in units of $\hbar\omega$, for a battery with an initial excitation probability $p$ and $j$ remaining charging and sensing cycles whose outcomes are retained, using the model developed in Sec.~\ref{sec:classical}. When no further cycles remain, the optimal extraction operation is determined by the current population, giving $v_0(p)=(2p-1)_+$. For each additional cycle, we average the work attainable from the updated population over all possible measurement outcomes. This gives the recurrence
\begin{equation}
 v_{j+1}(p)=\sum_mP(m|p)v_j\!\left(f_m(p)\right),
 \label{eq:backward}
\end{equation}
where $f_m$ is the conditional update in Eq.~\eqref{eq:fractional}. This recurrence allows us to evaluate the maximum work attainable when all measurement outcomes are available to the controller. For comparison with the hardware results, however, we use Eq.~\eqref{eq:matched-prediction}, which accounts for the restricted measurement history used in the implemented feedback protocol.

\section{Experiments on superconducting hardware}
\label{sec:implementation}

In moving from the theoretical model to its implementation on a superconducting processor, we need to account for the properties of the device at the time of the experiment. Measurements on transmons have shown that relaxation and dephasing times can fluctuate due to several mechanisms, including quasiparticle tunneling and environmental radiation~\cite{HW_Burnett2019,HW_Riste2013,HW_Gordon2022}. Such variations can affect circuit performance from one calibration interval to another~\cite{HW_Nation2023}. We therefore determine the spectator contrasts and battery assignment probabilities from experimental calibrations rather than relying solely on the reported device parameters.

The implementation of our extraction protocol relies on the ability to apply a conditional pulse during circuit execution. This capability has previously been demonstrated in feedback-based reset and through the development of low-latency control electronics for superconducting circuits~\cite{HW_Riste2012,HW_Salathe2018}. More recently, dynamic circuits have been used to compare direct feedforward with classical postprocessing and to implement the quantum Fourier transform~\cite{HW_Corcoles2021,HW_Baumer2024}. We make use of these capabilities to select the extraction operation according to the spectator measurement outcomes during the circuit. All circuits are implemented in Qiskit~\cite{HW_JavadiAbhari2024}, and the experimental procedures are documented in the circuit archives, acquisition data, and analysis scripts.

\subsection{Real-time feedback after one cycle}

We first investigate how the information acquired through the residual coupling can be used to extract work after a single charging and sensing cycle. We implement the sensing and feedback operations using the qubit layout in Fig.~\ref{fig:phoenix-chip} and the circuits in Fig.~\ref{fig:phoenix-protocol}. On Phoenix~\cite{IBMPhoenix2026}, we select Q86 as the battery and its neighbouring qubits Q76, Q85, Q87, and Q96 as the spectators. By preparing the battery in each of its two basis states and performing Ramsey measurements on the spectators, we obtain signed frequency shifts of $11.34$, $13.82$, $17.31$, and $9.44$ kHz, respectively. These shifts determine how much phase each spectator accumulates during the sensing interval. We choose the spectator measurement axes using independent calibration data and apply a common idle interval to all five qubits. Appendix~\ref{app:experiment-ramsey} compares these calibrations with independent Ramsey measurements and examines the spectator response at the selected sensing time.

In the one-cycle experiment, the battery is initialized in $\ket0$ and charged with a $\pi/2$ pulse. To realize the phase average for this diagonal input, we use eight equally weighted charging phases. We vary the nominal sensing time between $0$, $5$, $10$, and $20\,\mu$s, corresponding to implemented idle times of $0$, $4.992$, $9.984$, and $19.968\,\mu$s.

In the circuit with feedback, the four spectator measurement outcomes are stored in the classical register and used to select between $X$ and $\id$. The extraction rule is determined from the Ramsey and assignment calibrations before acquiring the experimental data. For comparison, we use a control circuit in which the charging and sensing operations remain unchanged, but the extraction operation is fixed to the identity. In both circuits, the battery is measured in $Z$ following the extraction operation, without an intervening spectator reset.

To predict the work extracted with feedback, we use a calibration model in which battery relaxation during the idle is accounted for first, and the resulting populations are then weighted by a product of calibrated Ramsey likelihoods. For each spectator, the likelihood incorporates the measured phase and visibility associated with the corresponding battery basis state, together with the spectator readout errors. We also include a further $1.84\,\mu$s of readout and feedforward time. This treatment approximates the joint dynamics in Eq.~\eqref{eq:HMM}, where the spectator likelihoods are instead integrated over one shared battery decay time.

The final battery population is obtained by correcting the measured excitation fraction for readout errors. For each circuit, we invert the calibrated binary readout matrix to obtain $p=(f-e_{01}^B)/(1-e_{01}^B-e_{10}^B)$, where $f$ is the measured excited fraction. The assignment probabilities obtained from the independent battery readout calibration are $e_{01}^B=0.0015$ and $e_{10}^B=0.0048$.

\begin{figure}[t]
\centering
\includegraphics{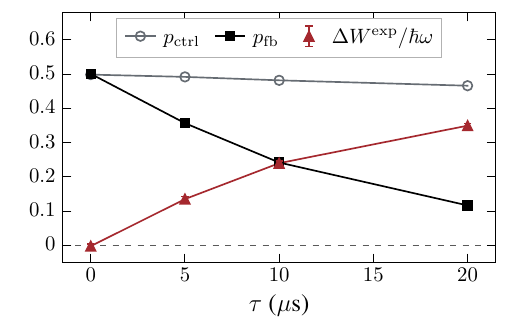}
\caption{Additional extracted work with real-time feedback after one cycle on IBM Phoenix. The assignment-corrected excited-state populations without ($p_{\rm ctrl}$) and with ($p_{\rm fb}$) feedback and the work gain $\Delta W^{\rm exp}=\hbar\omega(p_{\rm ctrl}-p_{\rm fb})$ are plotted as functions of the nominal sensing time $\tau$. The statistical standard errors of $\Delta W^{\rm exp}$ are at most $0.0071\,\hbar\omega$ and are smaller than the markers.}
\label{fig:single-cycle}
\end{figure}

The additional work extracted with feedback is reported in Fig.~\ref{fig:single-cycle}. Since the two circuits nominally prepare the same battery ensemble before extraction, the initial stored energy cancels when comparing the work obtained from them. Relative to the bare battery Hamiltonian $H_B$, the additional extracted work is estimated as $\Delta W^{\rm exp}=\hbar\omega(p_{\rm ctrl}-p_{\rm fb})$, where $p_{\rm ctrl}$ and $p_{\rm fb}$ denote the excited-state populations measured without and with feedback, respectively. Within Eq.~\eqref{eq:HZZ}, the spectral width of the interaction is $h\sum_j|\zeta_j|$, which is approximately $h\times51.9$ kHz for the selected qubit layout. In interpreting the measured energy difference, we must also consider that unequal dissipation during the final operations can contribute to the estimator.

We estimate the statistical uncertainties using a pooled binomial model, treating the assignment calibration as fixed. For independent measurements with fixed sampling across the charging phases, the pooled binomial variance provides an upper bound on the statistical variance.

At zero sensing delay, the estimated work gain is consistent with zero, as expected when the spectators have not had time to accumulate information about the battery occupation. As we increase the sensing time, the spectator outcomes become more informative and the work gain increases over the tested delays. At the longest nominal delay of $20\,\mu$s, feedback allows us to extract approximately $0.35\,\hbar\omega$ of additional work. This result is close to the prediction of the calibrated model and remains essentially unchanged when evaluated directly from the uncorrected readout probabilities.

To examine the effect of the feedback operation more closely, we separate the measured battery populations according to the extraction operation selected by the controller. At the longest sensing delay, we observe a clear population inversion for the measurement records assigned $X$, whereas the battery population remains nearly unchanged for those assigned $\id$. This behaviour is consistent with the intended feedback mechanism. Appendix~\ref{app:experiment-feedback} provides further details on these conditional populations and estimates the additional delay that would be necessary for relaxation alone to account for the measured work gain.

\subsection{Unconditional and conditional extraction after repeated cycles}
\label{sec:hardware-depth}

Having investigated work extraction after a single sensing cycle, we now consider how the protocol performs when charging and sensing are repeated before the extraction operation. We use the same qubit layout on Phoenix, keeping the charging pulse and sensing time fixed while varying the number of cycles. The charging pulse changes the occupation of an energy eigenstate with probability $q=0.10$, and the sensing time is fixed at $10\,\mu$s. We use circuits with $N=1,2,4,6,8,10,12,16,20$ cycles, measuring and resetting the spectators at the end of each cycle.

Unlike the single-cycle experiment, the repeated protocol allows information acquired during earlier sensing cycles to contribute to the final extraction decision. The conditional pulse is applied to the battery in real time after the last sensing cycle and is selected by Eq.~\eqref{eq:matched-prediction} using the most recent spectator outcomes. For each cycle number, both the conditional extraction rule and the fixed extraction unitary are determined from measurements acquired independently of those used to evaluate the extracted work.

\begin{figure*}[t]
\centering
\includegraphics{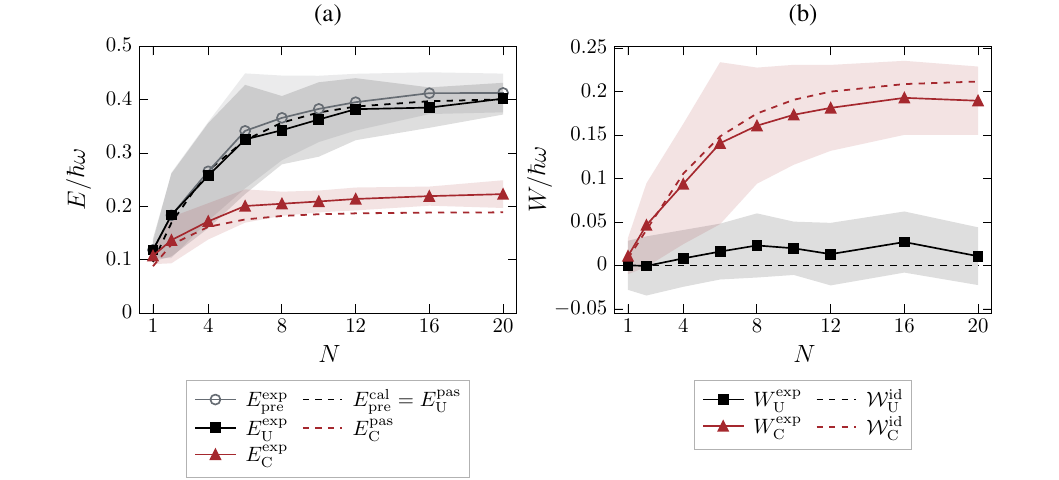}
\caption{Energy and work as functions of the number of cycles $N$ for unconditional (\(\mathrm U\)) and conditional (\(\mathrm C\)) extraction at $q=0.10$ and $\tau=10\,\mu$s. (a) Solid lines with markers show the measured stored energy $E_{\rm pre}^{\rm exp}$ and the final energies $E_j^{\rm exp}$. Dashed lines show the calibrated stored energy $E_{\rm pre}^{\rm cal}$ and the passive energies $E_j^{\rm pas}$ for ideal execution. The unconditional state is passive in the model, so $E_{\rm U}^{\rm pas}=E_{\rm pre}^{\rm cal}$. (b) The measured work estimates $W_j^{\rm exp}=E_{\rm pre}^{\rm exp}-E_j^{\rm exp}$ are compared with the ideal work $\mathcal W_j^{\rm id}=E_{\rm pre}^{\rm cal}-E_j^{\rm pas}$. Shading spans one sample standard deviation across the 32 phase sequences. In (b), the standard deviation is computed from the paired differences.}
\label{fig:phoenix-depth-sweep}
\end{figure*}

Following the approach used in our previous work, Ref.~\cite{Elyasi2025}, we estimate the extracted work from separate measurements of the battery energy before and after the extraction operation. The first circuit measures the battery in the $Z$ basis after the final sensing cycle, before any extraction unitary is applied. The second and third circuits measure the battery after unconditional and conditional extraction, respectively. The three resulting excited-state populations $p_{\rm pre},p_{\rm U},p_{\rm C}$ are corrected using the independent battery readout calibration. With respect to the bare battery Hamiltonian, the experimental work estimates are then given by
\begin{equation}
 W_j^{\rm exp}=E_{\rm pre}^{\rm exp}-E_j^{\rm exp}
 =\hbar\omega(p_{\rm pre}-p_j),\qquad j=\mathrm U,\mathrm C .
 \label{eq:matched-measured-work}
\end{equation}
In addition to the final battery measurement, the conditional circuit records the spectator outcomes used by the controller to select the extraction pulse. To compare the extraction protocols under the same charging conditions, we interleave the three circuits for each of 32 independently sampled charging-phase sequences.

Figure~\ref{fig:phoenix-depth-sweep}(b) shows how the estimated extracted work evolves with the number of charging and sensing cycles and compares the experimental results with the corresponding ideal predictions. Although energy accumulates in the battery over successive cycles, the unconditional state remains passive in the model over the cycle numbers considered. Consequently, the model predicts zero extractable work without access to the measurement record. Conditioning the extraction operation on the spectator outcomes, on the other hand, makes part of this stored energy accessible.

On the processor, the energy estimates can also be influenced by battery relaxation between the spectator readout and the final battery measurement. To reduce differences arising from circuit timing, the circuits with and without feedback request the same nominal duration for the extraction operation. The experimental calibration, conditional branching instructions and uncertainty calculation are described in Appendix~\ref{app:hardware-depth}.

The difference between unconditional and conditional extraction becomes particularly clear as the number of cycles increases. At \(N=16\), the work extracted with feedback is substantially larger than that obtained with the fixed extraction operation. The additional work made available by feedback, \(W_{\rm C}^{\rm exp}-W_{\rm U}^{\rm exp}\), reaches approximately \(0.17\,\hbar\omega\), with a \(95\%\) paired resampling interval well above zero. The measured conditional work is also close to the prediction of the independently calibrated model. The small nonzero experimental estimate obtained with the fixed identity operation is consistent with relaxation or unequal timing in the measurement circuits.

Increasing the circuit depth further does not appear to provide a substantial increase in the extracted work over the final interval tested. At \(N=20\), the estimated conditional work remains close to that obtained at \(N=16\). The \(90\%\) resampling interval for the difference between these estimates lies entirely within the prespecified equivalence margin of \(\pm0.02\,\hbar\omega\), although its lower endpoint is close to the bound. The experimental results therefore support a plateau over the final interval investigated, consistent with the approach to stationary work predicted for a controller retaining a fixed number of measurement outcomes. While the independently calibrated model captures this behaviour, it overestimates the conditional work for the longest circuit.

\section{Conclusions}
\label{sec:conclusions}

We have demonstrated daemonic work extraction from a transmon battery using the residual $ZZ$ interaction with four neighboring spectator qubits. The interaction converts the battery occupation into a set of Ramsey phases, providing a measurement record without directly driving transitions between the battery energy levels. Our sensing model accounts for the fact that a single battery relaxation event changes the phase accumulation of all four spectators. For independent, uniformly distributed charging phases unknown to the controller, the conditional battery state remains diagonal, and optimal feedback reduces to a Bayesian decision: apply a flip when the posterior excited-state population exceeds one half. In this regime, the daemonic gain has a direct interpretation as the reduction in Bayes error, expressed in units of the battery energy gap.

We implemented this protocol on IBM Phoenix, using the spectator measurement outcomes to select the extraction operation during the circuit. After sixteen charging and sensing cycles, conditional extraction yielded an estimated work of $0.1929\,\hbar\omega$, compared with $0.0270\,\hbar\omega$ for the fixed operation, corresponding to an additional $0.1659\,\hbar\omega$ of extracted work. We further investigated the dependence on circuit depth up to twenty cycles using a controller that retained up to two recent measurement outcomes. The measured conditional work supports a plateau over the final interval tested. An independently calibrated model captures the approach to this plateau, although it overestimates the work in the longest circuit. The populations resolved according to the selected extraction operation exhibit the inversion expected from the feedback rule.

These results establish residual spectator interactions as a practical resource for extracting work through measurement-based feedback. They show how information acquired from neighboring qubits can be used to infer the state of a quantum battery and adapt its discharge operation within a circuit. More broadly, they connect Bayesian inference, quantum measurement and work extraction in a programmable superconducting processor.

\section*{Code and data availability}

All materials needed to reproduce the results of this work, including the compiled circuits, individual measurement records, frozen calibration data, processed data for every figure and table, and the analysis code, are openly available on Zenodo~\cite{elyasi2026zenodo} (\href{https://doi.org/10.5281/zenodo.24527678}{doi:10.5281/zenodo.24527678}). The data and code are released under the CC~BY~4.0 and MIT licenses, respectively. The development repository is available at \href{https://github.com/nelyasi/residual-zz-quantum-battery}{github.com/nelyasi/residual-zz-quantum-battery}.

\section*{Acknowledgments}

We thank Chalmers Next Labs for providing premium access to IBM Quantum hardware, including the latest IBM Nighthawk processors. OpenAI Codex (GPT-6.2) was used to assist with scripting, numerical verification, and the derivations of Theorem~1 and Proposition~1, under the author's direction and with the author checking each derivation. Claude (Anthropic, Claude Opus 5.5) was used to assist with the organization of the code archive and figure scripts. The author verified the reproducibility of all released results from the raw measurement data.
\appendix

\section*{Appendices}

In Appendices~\ref{app:kraus} and~\ref{app:contrast}, we derive the measurement operators associated with the residual $ZZ$ interaction and account for the effects of noise on the spectator contrast. Appendices~\ref{app:backaction} and~\ref{app:ergotropy} address the measurement back-action and the extraction of work from the resulting battery states. The derivations of the conditional dynamics and the corresponding bounds on extractable work are presented in Appendices~\ref{app:diag}--\ref{app:asymptotic-work}. Finally, Appendices~\ref{app:experiment-feedback}--\ref{app:hardware-depth} provide further details on the experimental validation, independent calibrations and estimation of measurement uncertainties.

\section{Spectator measurement operators}
\label{app:kraus}

To derive the measurement operators acting on the battery, we first consider its interaction with a single spectator. Let the battery be in $\ket b$ and spectator $j$ in $\ket+=(\ket0+\ket1)/\sqrt2$. Since $H_{ZZ}$ is diagonal in the computational basis, the component $\ket b\ket n$ with spectator occupation $n\in\{0,1\}$ acquires the phase $e^{-i2\pi\zeta_j\tau bn}$ during the interaction. The joint evolution is therefore given by
\begin{equation}
\ket b\ket+\ \mapsto\ \ket b\,\frac{\ket0+e^{-ib\varphi_j}\ket1}{\sqrt2},\qquad \varphi_j=2\pi\zeta_j\tau .
\end{equation}
More generally, if the battery is initially prepared in a superposition $\sum_b c_b\ket b$, the resulting joint state reads $\sum_b c_b\ket b\otimes(\ket0+e^{-ib\varphi_j}\ket1)/\sqrt2$. In this way, the information about the battery occupation is encoded in the phase of the spectator.

We access this information by measuring the spectator in the equatorial basis $\ket{\pm_\alpha}=(\ket0\pm e^{i\alpha}\ket1)/\sqrt2$. Noting that the corresponding bra contains the complex-conjugate phase $e^{-i\alpha}$, the projection associated with outcome $s=\pm1$ reads
\begin{equation}
\bra{s_\alpha}\frac{\ket0+e^{-ib\varphi_j}\ket1}{\sqrt2}=\frac{1+s\,e^{-i\alpha}e^{-ib\varphi_j}}{2}.
\end{equation}

Since this amplitude multiplies the battery component associated with occupation $b$, we can write the measurement operator as $K_s=\sum_b\frac{1+se^{-i(\alpha+b\varphi_j)}}{2}\ketbra bb$, recovering Eq.~\eqref{eq:kraus}. To verify the completeness of these operators, we introduce $x=\alpha+b\varphi_j$ and sum over the two possible measurement outcomes for a given battery eigenstate,
\begin{equation}
\sum_{s=\pm}\Big|\frac{1+se^{-ix}}{2}\Big|^2=\frac{(2+2\cos x)+(2-2\cos x)}{4}=1 .
\end{equation}

The probability of obtaining a particular outcome is then $P(s|b)=|K_s(b,b)|^2=\tfrac14|1+se^{-ix}|^2=\tfrac12(1+s\cos x)$, which gives Eq.~\eqref{eq:likelihood}.

We now choose the measurement basis that best distinguishes the battery energy eigenstates in terms of the spectator contrast. To this end, we consider the difference between the two $+$ probabilities. Denoting the phase acquired by the spectator by $\varphi$, this difference is given by $\tfrac12[\cos\alpha-\cos(\alpha+\varphi)]=\sin(\alpha+\tfrac{\varphi}{2})\sin\tfrac{\varphi}{2}$. Its absolute value is maximized when $\alpha+\varphi/2=\pi/2$ modulo $\pi$. We therefore choose $\alpha^\star=\pi/2-\varphi/2$, for which the outcome probabilities take the form $P(s|b)=\tfrac12[1+s(-1)^b\sin(\varphi/2)]$, recovering the symmetric likelihood in Eq.~\eqref{eq:contrast}.

Extending this derivation to all four spectators is straightforward since the conditional phase interactions commute. The joint measurement operator is given by $K_m=\prod_jK^{(j)}_{s_j}$, and the corresponding likelihood for a given battery energy eigenstate is $P(m|b)=\prod_jP(s_j|b)$.

\section{Spectator contrast in the presence of noise}
\label{app:contrast}

Having derived the spectator contrast in the ideal case, we now examine how it is affected by decoherence, readout errors and relaxation of the battery during the sensing interval. Let us first consider the effect of decoherence on the spectator itself. During the idle, local amplitude damping and pure dephasing reduce the off-diagonal element of the spectator state by a factor $\eta_j=e^{-\tau/T_2^{(j)}}$. Since it is this coherence that we probe through the equatorial measurement, the outcome probability becomes $P(s|b)=\tfrac12[1+s\eta_j\cos(\alpha+b\varphi_j)]$. The spectator contrast is thus reduced by the same factor $\eta_j$.

The contrast accessible to the controller is further reduced by readout assignment errors. After the basis rotation, the outcome $+$ is associated with the computational bit $0$. Accounting for the probability of incorrectly assigning either outcome, we obtain $P_{\rm obs}(+|b)=(1-e_{01})P(+|b)+e_{10}P(-|b)$. Taking the difference between the probabilities for $b=0$ and $b=1$, the constant contribution cancels, leaving a further reduction in the contrast by a factor $1-e_{01}-e_{10}$.

We now consider the effect of battery relaxation. If the battery enters the idle in $\ket1$, it may decay before the spectators are measured. To first order in $\tau/T_1^B$, the probability of such an event is $\tau/T_1^B$, with the decay time conditionally distributed uniformly over $[0,\tau]$ to leading order. Since the spectator accumulates the occupation-dependent phase only while the battery remains excited, a decay at time $t$ results in a phase $\varphi_jt/\tau$. For the measurement axis chosen in Eq.~\eqref{eq:contrast}, and before accounting for spectator decoherence and assignment errors, the outcome probability is then $P(+|\text{decay at }t)=\tfrac12\{1+\sin[\varphi_j(\tfrac12-t/\tau)]\}$. Averaging over the possible decay times gives $\tfrac12$, as the sine term is odd about $t=\tau/2$. Weighting the contributions from trajectories in which the battery remains excited and those in which it relaxes, we obtain
\begin{equation}
P(+|1)\simeq\Big(1-\frac{\tau}{T_1^B}\Big)\frac{1-c_j}{2}+\frac{\tau}{T_1^B}\cdot\frac12,
\end{equation}
Subtracting this expression from $P(+|0)$, we recover the contrast $c_j(1-\tau/2T_1^B)$ to first order. Including all three corrections gives Eq.~\eqref{eq:contrast_noisy}. It is important to note that this expression describes the marginal contrast of one spectator. Asymmetric assignment errors also introduce a shift in the midpoint of the outcome probabilities, as accounted for in Eq.~\eqref{eq:readout_bias}. Moreover, since the same battery relaxation event affects all four spectators, their joint measurement statistics must be obtained by averaging over a common decay time.

\section{Back-action and the information--disturbance relation}
\label{app:backaction}

We now examine how acquiring information from the spectators affects the battery state itself. If we discard the measurement outcome, the post-measurement state of the battery is given by $\sum_sK_s\varrho K_s^\dagger$. Since the Kraus operators are diagonal and satisfy the completeness relation, the battery populations remain unchanged. Its coherence, however, is modified by a factor $\kappa$, which we obtain by multiplying the two diagonal elements of each Kraus operator, taking the complex conjugate of the one associated with the excited state, and summing over the measurement outcomes,
\begin{equation}
\begin{aligned}
\kappa&=\sum_{s=\pm}K_s(0,0)K_s(1,1)^*\\
&=\sum_{s=\pm}\frac{(1+se^{-i\alpha})(1+se^{i(\alpha+\varphi)})}{4}=\frac{1+e^{i\varphi}}{2},
\end{aligned}
\end{equation}
where the terms linear in $s$ cancel between the two outcomes. We thus find $|\kappa|=|\cos(\varphi/2)|$, independently of the choice of measurement basis $\alpha$. For the measurement axis that maximizes the contrast, we have $c=\sin(\varphi/2)$, from which it follows that $c^2+|\kappa|^2=1$. This relation captures the trade-off between our ability to distinguish the battery energy eigenstates through spectator measurements and the amount of coherence retained by the battery when the measurement outcome is discarded. If, instead, we retain the outcome and both amplitudes are nonzero, the relative phase $\arg K_s(1,1)-\arg K_s(0,0)$ contributes to the azimuthal angle of the conditional Bloch vector and must be taken into account when choosing the extraction unitary in Eq.~\eqref{eq:Uopt}.

\section{Qubit ergotropy and the optimal extraction unitary}
\label{app:ergotropy}

We begin by finding the minimum energy that a qubit can reach under a unitary transformation. For a state described by the Bloch vector $\rvec$, the eigenvalues of its density matrix are $\lambda_\pm=(1\pm|\rvec|)/2$. The passive state is obtained by assigning the larger eigenvalue $\lambda_+$ to the ground state $\ket0$ and the smaller eigenvalue $\lambda_-$ to the excited state $\ket1$. The corresponding passive energy is therefore $\hbar\omega\lambda_-=\tfrac{\hbar\omega}{2}(1-|\rvec|)$.

Subtracting the passive energy from the initial energy given in Eq.~\eqref{eq:bloch}, we obtain the ergotropy of the qubit, $\mathcal E=\tfrac{\hbar\omega}{2}(1-r_z)-\tfrac{\hbar\omega}{2}(1-|\rvec|)=\tfrac{\hbar\omega}{2}(|\rvec|-r_z)$.

On the Bloch sphere, bringing the battery to its passive state amounts to aligning its Bloch vector with the ground-state direction. This can be achieved through two successive rotations. We first apply $R_z(-\alpha)$ to remove the azimuthal angle $\alpha$, bringing the Bloch vector into the $xz$ plane, where it takes the form
\[
|\rvec|(\sin\beta,0,\cos\beta).
\]
The second rotation, about the $y$ axis by an angle $-\beta$, aligns the Bloch vector along $|\rvec|\hat z$, thereby extracting the ergotropy of the initial state.

To see how sensitive the extracted work is to the estimation of the battery coherence phase, let us assume that the estimated azimuthal angle differs from its actual value by $\delta$. The first rotation then leaves a residual azimuthal angle $-\delta$. Applying the same polar rotation as before, we obtain the final longitudinal component
\[
r'_z=|\rvec|(\sin^2\beta\cos\delta+\cos^2\beta).
\]
The work extracted by this unitary is $\hbar\omega(r'_z-r_z)/2$. Subtracting it from the ergotropy gives the work lost due to the imperfect estimation of the azimuthal angle, as expressed in Eq.~\eqref{eq:azimuth_loss}.

Finally, the expression for qubit ergotropy allows us to see directly why retaining the measurement record cannot reduce the maximum extractable work. Since the norm $|\rvec|$ is convex in $\varrho$, whereas $r_z$ is linear, ergotropy is a convex function of the battery state. It follows that optimizing the extraction unitary for each conditional state separately and then averaging over the measurement records gives $\sum_\gamma P(\gamma)\mathcal E(\varrho_\gamma)\ge\mathcal E(\bar\varrho)$.

\section{Diagonality under charging with random phases}
\label{app:diag}

We show here that, starting from the ground state, the battery remains diagonal in the energy basis after each charging and sensing cycle when the charging phases are drawn independently and uniformly and are unknown to the controller. Let us first examine the action of the charging pulse. In the energy basis of the battery, Eq.~\eqref{eq:kick} takes the form
\begin{equation}
C_{\theta,\phi}=\begin{pmatrix}\cos\frac\theta2&-ie^{-i\phi}\sin\frac\theta2\\-ie^{i\phi}\sin\frac\theta2&\cos\frac\theta2\end{pmatrix}.
\end{equation}

Since the off-diagonal elements of this matrix have equal squared moduli, the probability of inducing a transition between the battery energy eigenstates is independent of the charging phase $\phi$,
\[
|\bra1C\ket0|^2=|\bra0C\ket1|^2=\sin^2(\theta/2)\equiv q.
\]
For a battery initially in the diagonal state $\operatorname{diag}(1-p,p)$, the populations after charging are $(1-p)(1-q)+pq$ and $(1-p)q+p(1-q)$, respectively. The excited-state population thus evolves according to $p\mapsto q+(1-2q)p$.

Although the populations are independent of the charging phase, the same is not true for the coherence generated by the pulse. For the diagonal input state considered above, the off-diagonal element after charging is given by $\bra0C\varrho C^\dagger\ket1=(1-p)C_{00}C_{10}^*+pC_{01}C_{11}^*=\tfrac{i}{2}(1-2p)e^{-i\phi}\sin\theta$. Averaging over the unknown charging phase eliminates this coherence, since the current phase is independent of the battery state before charging, conditional on the preceding measurement record, and the conditional mean of $e^{i\phi}$ vanishes. It is worth emphasizing that drawing the phase from a uniform distribution is not sufficient if the same unknown phase is used throughout the protocol. For instance, starting from the ground state, two successive equal charging pulses without an intermediate sensing step lead to an excitation probability of $\sin^2\theta$ when their phases are identical, whereas independent uniformly distributed phases give $2q(1-q)$.

Let us now consider what happens to the battery during the sensing stage. We denote the unnormalized spectator block associated with battery occupation $b$ by $R_b$. Since the battery enters the sensing interval in a diagonal state, the joint battery--spectator state has no off-diagonal blocks in the battery index. Neither the diagonal interaction Hamiltonian nor local dephasing generates such blocks, while battery relaxation transfers weight from the excited-state block to the ground-state block. The evolution of these blocks is consequently governed by
\begin{equation}
\dot R_1=(\mathcal L_1-\nu)R_1,\qquad
\dot R_0=\mathcal L_0 R_0+\nu R_1,
\label{eq:battery_blocks}
\end{equation}
where $\mathcal L_b$ is the sum of the four independent spectator generators for a given battery occupation $b$. The term $\nu R_1$ accounts for the transfer of the spectator state from the excited-state block to the ground-state block when the battery relaxes.

Conditioning on a spectator measurement outcome amounts to applying the corresponding readout effect to each block and tracing over the spectator degrees of freedom. This changes the relative weights of the battery populations without generating coherence between its energy eigenstates. The subsequent relaxation during readout and the next phase-averaged charging pulse also preserve diagonality. Starting from $\ketbra00$, we can therefore apply the same argument inductively to every charging and sensing cycle, regardless of the measurement record obtained.

\section{Hidden Markov model and log-odds filter}
\label{app:filter}

To obtain the joint probabilities of battery transitions and spectator measurement outcomes, we start from the block dynamics in Eq.~\eqref{eq:battery_blocks}. The evolution of the excited-state block can be solved independently and is given by $e^{-\nu\tau}e^{\tau\mathcal L_1}R_1(0)$. Substituting this solution into the equation for the ground-state block, we find that the contribution arising from battery relaxation is $\int_0^\tau\nu e^{-\nu t}e^{(\tau-t)\mathcal L_0}e^{t\mathcal L_1}R_1(0)\,dt$. This expression has a simple physical interpretation: the battery relaxes at time $t$ with an exponentially distributed waiting time, while the spectators evolve according to $\mathcal L_1$ before the relaxation event and $\mathcal L_0$ afterwards.

Upon evaluating the spectator measurement probabilities, the trajectories in which the battery remains excited give the lower-right entry of $S_m$, whereas those in which it relaxes contribute to the upper-right entry through an integral over the common decay time. The upper-left entry corresponds to the battery entering the sensing interval in $\ket0$. Accounting also for the charging pulse before sensing and the additional relaxation during readout, we recover the matrix $A_m$ in Eq.~\eqref{eq:HMM}. All its entries are nonnegative, and the sum over all possible measurement outcomes, $\sum_m A_m$, is column stochastic. By normalizing the two-component population vector associated with each measurement record, we obtain the conditional update in Eq.~\eqref{eq:logodds}.

The physical meaning of this update becomes particularly transparent when we neglect battery relaxation during the sensing interval, in which case $S_m$ is diagonal. Assuming symmetric assignment errors, the observed spectator contrast is $c_j^{\rm obs}=(1-e_{01,j}-e_{10,j})\eta_j\sin(\varphi_j/2)$. Starting with the excited-state population after charging, $p'=q+(1-2q)p$, we use Bayes' rule to obtain the log-odds immediately after the spectator measurements,
\begin{equation}
\ell''=\logit(p')-\sum_j s_j\ln\frac{1+c_j^{\rm obs}}{1-c_j^{\rm obs}} .
\end{equation}
Each spectator outcome thus contributes an additive correction to the log-odds, weighted by its observed contrast. Including battery relaxation during readout gives the posterior population at the end of the cycle, $p_k=r/(1+e^{-\ell''})$. This independent contribution of the spectator outcomes no longer holds when the battery can relax during sensing. In that case, the same decay event determines both the phases acquired by the spectators and the final battery occupation. It is precisely this dependence that is accounted for by the joint transition and measurement probabilities in Eq.~\eqref{eq:HMM}.

\section{Proof of Theorem~\ref{thm:gain}}
\label{app:theorem}

Let us consider a battery whose state is diagonal in the energy basis, with excited-state population $p$. Depending on the ordering of its populations, the optimal extraction operation is either a flip or the identity. The corresponding ergotropy, in units of the battery energy gap, can be written as $\max(0,2p-1)=p-\min(p,1-p)$. This follows directly by noting that for $p>1/2$ the minimum is $1-p$, whereas for $p\le1/2$ it is $p$.

Averaging the conditional populations over all possible measurement records, the law of total probability gives
\[
\E_\gamma p_\gamma=\sum_\gamma P(\gamma)P(b_N{=}1|\gamma)=\pbar.
\]
We can therefore express the daemonic ergotropy as $\mathcal E_{\rm D}=\hbar\omega(\pbar-\Perr)$, where $\Perr=\E_\gamma\min(p_\gamma,1-p_\gamma)$.

To understand the physical meaning of $\Perr$, consider a controller that assigns a battery occupation $\hat b(\gamma)$ to each measurement record. The probability of making an incorrect assignment satisfies $\Pr[\hat b\ne b_N]=\E_\gamma P(b_N\ne\hat b|\gamma)\ge\E_\gamma\min(p_\gamma,1-p_\gamma)$. By choosing the more probable occupation for each record, the MAP rule attains this lower bound. Hence, $\Perr$ is precisely the Bayes error associated with inferring the final battery occupation from the spectator measurements.

Without access to the measurement record, the controller only knows the unconditional battery state $\bar\varrho=\operatorname{diag}(1-\pbar,\pbar)$, whose ergotropy is $\mathcal E(\bar\varrho)=\hbar\omega[\pbar-\min(\pbar,1-\pbar)]$. Subtracting this quantity from $\mathcal E_{\rm D}$ gives the daemonic gain in Eq.~\eqref{eq:gain}. Its nonnegativity follows from the fact that a controller with access to the measurement record can always choose to ignore it and make the same constant decision, for which the probability of error is $\min(\pbar,1-\pbar)$. The additional work made available by the measurements is thus directly proportional to the reduction in the minimum probability of incorrectly assigning the battery occupation.

\section{Proof of Proposition~\ref{prop:info}}
\label{app:infobound}

Having established the connection between the daemonic gain and the probability of incorrectly inferring the battery occupation, we can now ask how much additional work can be extracted for a given amount of information. To this end, we introduce the conditional error function $f(p)=\min(p,1-p)$, which satisfies $|f(p)-f(q)|\le|p-q|$. Using this property in Eq.~\eqref{eq:gain}, together with Pinsker's inequality for the two Bernoulli distributions describing the conditional and unconditional battery occupations, we obtain
\begin{align}
\frac{G}{\hbar\omega}
&= f(\pbar)-\E_\gamma f(p_\gamma)
 \le \E_\gamma |p_\gamma-\pbar|\\
&\le \E_\gamma\sqrt{\frac{\ln2}{2}
 D_2\big(P_{b_N|\gamma}\|P_{b_N}\big)}\\
&\le\sqrt{\frac{\ln2}{2}I(b_N;\gamma)}.
\end{align}
Here $D_2$ denotes the relative entropy in bits. Averaging the relative entropy between the conditional and unconditional occupation distributions over all measurement records gives the mutual information $I(b_N;\gamma)$, while the last inequality follows from the concavity of the square root.

To derive a bound that also accounts for the prior battery population, we use the symmetry of the binary entropy $h_2$ about $1/2$. This allows us to write the conditional entropy as $h_2(\pbar)-I=\E_\gamma h_2(\min(p_\gamma,1-p_\gamma))\le h_2(\Perr)$, where the inequality follows from the concavity of the binary entropy. Since the binary entropy is monotonically increasing on $[0,1/2]$, we can invert it to obtain a lower bound on the Bayes error and, consequently, the upper bound on the daemonic gain given in Eq.~\eqref{eq:entropy_bound}. Equality is attained when the two possible posterior populations are $\delta_I$ and $1-\delta_I$, with their respective probabilities chosen such that the average population recovers the prior $\pbar$.

Finally, we can examine the tightness of the bound obtained from Pinsker's inequality by considering an unbiased battery and a weak symmetric sensor with contrast $c\ge0$ after relabeling its outcomes. The corresponding posterior populations are $(1\pm c)/2$, yielding a daemonic gain $G/(\hbar\omega)=c/2$ and mutual information $I=1-h_2((1+c)/2)=c^2/(2\ln2)+O(c^4)$. Substituting these expressions into the bound shows that equality is attained to leading order in the sensor contrast.

\section{Readout contrast and daemonic gain}
\label{app:threshold}

We first examine how much contrast is needed to obtain a daemonic gain from the measurement of one spectator. Consider the contrast-maximizing readout with $c\ge0$ and a prior battery population $\pbar\le1/2$, for which the unconditional battery state is already passive. The joint probabilities associated with the outcome $-$ are $P(-,1)=\pbar(1+c)/2$ and $P(-,0)=(1-\pbar)(1-c)/2$. This outcome makes a flip energetically favourable only if $\pbar(1+c)>(1-\pbar)(1-c)$, or equivalently, $c>1-2\pbar$. The $+$ outcome, on the other hand, leaves the conditional battery state passive and therefore gives no extractable work. Using $\mathcal E(\varrho_m)P(m)=\hbar\omega\max[0,P(m,1)-P(m,0)]$, we obtain $\mathcal E_{\rm D}=\hbar\omega\sum_m\max[0,P(m,1)-P(m,0)]$ and hence $G_1=\tfrac{\hbar\omega}{2}\max[0,c-(1-2\pbar)]$.

Let us now extend this argument to four ideal spectators in the absence of battery relaxation. For a given measurement outcome $m$, the posterior odds are $\frac{\pbar}{1-\pbar}\prod_j\frac{1-s_jc_j}{1+s_jc_j}$. The outcome providing the strongest evidence in favour of the excited state is obtained by choosing $s_j=-\operatorname{sgn}(c_j)$ for each spectator with nonzero contrast. Requiring the corresponding posterior odds to exceed one gives the threshold in Eq.~\eqref{eq:threshold}. For a nontrivial prior, perfect discrimination by a spectator is recovered in the limit $|c_j|\to1$. When battery relaxation is present, the same reasoning applies, but the decision must be based on the joint probabilities given in Eq.~\eqref{eq:last_gain}.

So far, we have chosen the spectator measurement basis to maximize the contrast. Alternatively, we can ask which measurement allows us to extract the largest amount of work for a given battery prior. Let $\varrho_b=\ketbra{\psi_b}{\psi_b}$ denote the pure equatorial state of the spectator conditioned on the battery occupation $b$. The optimal binary measurement is obtained by projecting onto the positive and negative eigenspaces of $\Delta=p\varrho_1-(1-p)\varrho_0$. Since the trace of this operator is $2p-1$ and its determinant is $-p(1-p)c^2$, its trace norm is given by $\|\Delta\|_1=\sqrt{(1-2p)^2+4p(1-p)c^2}$. Using Eq.~\eqref{eq:gain}, the corresponding work gain reads $\big(\|\Delta\|_1-|2p-1|\big)\hbar\omega/2$. Notice that the traceless part of $\Delta$ lies in the equatorial plane of the spectator Bloch sphere. The optimal measurement can therefore be implemented within our Ramsey protocol simply by adapting the readout axis to the prior battery population.

\section{Correlation time of the battery occupation}
\label{app:memory}

To understand how long the information acquired in a given sensing cycle remains relevant to the battery occupation, we examine the unconditional transition matrix $A=\sum_mA_m=\Gamma T_q$. Its two off-diagonal entries describe the excitation and relaxation probabilities over a complete cycle, given by $a=(1-\gamma_\downarrow)q$ for $0\to1$ and $b=q+\gamma_\downarrow(1-q)$ for $1\to0$, respectively. Since the matrix is column stochastic, it has an eigenvalue $1$, while the other eigenvalue is $\lambda_2=1-a-b=(1-2q)(1-\gamma_\downarrow)$. The latter determines how quickly the battery loses memory of its previous occupation. By iterating the conditional mean of the occupation, we obtain the covariance between subsequent cycles, $\operatorname{Cov}(b_k,b_{k+n})=\operatorname{Var}(b_k)\lambda_2^n$.

For $0<|\lambda_2|<1$, the envelope of the covariance decays exponentially with a characteristic correlation time $n_c=-1/\ln|\lambda_2|$, expressed in units of charging and sensing cycles. When $\lambda_2$ is negative, the correlations alternate in sign, whereas for $\lambda_2=0$ the covariance vanishes after one cycle. In the limit of weak charging and small relaxation probabilities, expanding in $q$ and $\gamma_\downarrow$ gives $n_c\approx1/(2q+\gamma_\downarrow)$. Both charging and relaxation thus reduce the time over which earlier spectator measurements remain informative about the battery occupation.

\AtBeginEnvironment{thebibliography}{\raggedright}
\section{Bounds on the daemonic ergotropy in the stationary regime}
\label{app:asymptotic-work}

We now examine the behaviour of the daemonic ergotropy as the number of charging and sensing cycles increases. Following Eq.~\eqref{eq:backward}, we denote by $v_d(p)$ the dimensionless work available after $d$ observed cycles, starting from a battery with excitation probability $p$. Once the unconditional population has reached its stationary value $p_*$, the work available to a controller that retains only the last $d$ measurement outcomes is given by $L_d=v_d(p_*)$. Since access to additional measurements cannot reduce the maximum extractable work, $L_d$ increases monotonically towards a limit $w_*$. To bound this limit from above, we consider a controller that knows the actual battery occupation at the beginning of the last $d$ cycles and has access to all subsequent measurement outcomes. Given this initial occupation, any earlier observations provide no additional information about the evolution within this window or the final battery occupation. We thus obtain
\begin{equation}
 v_d(p_*)\le w_*\le (1-p_*)v_d(0)+p_*v_d(1).
 \label{eq:stationary-window}
\end{equation}

To establish the convergence of these bounds, we examine how sensitive the Bayesian filter is to its initial population. Assuming strictly positive outcome matrices, we write $A_m=\bigl(\begin{smallmatrix}a&b\\c&e\end{smallmatrix}\bigr)$. The range of the corresponding log-odds map in Eq.~\eqref{eq:logodds} has width $D_m=|\ln(ae/bc)|$, and differentiating the map gives a maximum absolute slope of $\tanh(D_m/4)$. Defining $D=\max_m D_m$ and $\rho=\tanh(D/4)<1$, we find that the final log-odds of the two filters, initialized with different priors but conditioned on the same measurement record, differ by at most $D\rho^{d-1}$. Since the derivative of the logistic function is bounded by $1/4$ and the function $\max(0,2p-1)$ is $2$-Lipschitz, the difference between the upper and lower bounds in Eq.~\eqref{eq:stationary-window} cannot exceed $D\rho^{d-1}/2$.

The same argument allows us to connect the stationary result to our protocol, in which the battery is initially prepared in its ground state. After $N$ cycles, the work available from the complete measurement record can be bounded using the last $d$ cycles, replacing the stationary population $p_*$ with the unconditional population $\bar p_{N-d}$ at the beginning of this window. For any fixed $d$, this population approaches $p_*$ as the number of cycles increases. Since the gap between the bounds vanishes as the window length increases, taking the window length to infinity establishes the convergence of the complete-record daemonic ergotropy to the stationary value $w_*$, also for a battery starting from its ground state.

\section{Populations conditioned on the extraction operation}
\label{app:experiment-feedback}

To examine the action of the feedback pulse more closely, we separate the experimental data according to the spectator outcomes and the corresponding extraction operations. In the feedback circuit, the four measured spectator bits $o_j$ are stored in a classical register. We represent the joint outcome by the integer $M=o_1+2o_2+4o_3+8o_4$, where the spectators are ordered as Q76, Q85, Q87, Q96 and $o_j=0$ corresponds to $s_j=+1$. At zero idle, the calibrated feedback rule selects $X$ for outcomes $\{5,7,12,13,14,15\}$, while at $4.992$, $9.984$, and $19.968\,\mu$s it selects $X$ for $\{3,7,9,10,11,13,14,15\}$. For the remaining outcomes, the battery is left unchanged. These rules were determined from the calibration model before running the feedback circuits. Each circuit samples charging phases $2\pi k/8$ for $k=0,\ldots,7$.

For each spectator outcome, the data archive contains its frequency together with the assignment-corrected battery populations obtained from the reference tomography and feedback circuits. Since the outcome frequencies in the reference archive are pooled across the $X$, $Y$, and $Z$ measurements, we reconstruct the statistics for each measurement basis by requiring consistency with all stored fractions. This procedure gives a unique reconstruction for each of the four delays. For the feedback experiment, we use the outcome frequencies and final battery populations obtained from the $Z$ measurements. The reconstructed statistics are consistent with the results reported in Fig.~\ref{fig:single-cycle}.

Note that the reference tomography $Z$ data were acquired independently of the feedback and control measurements. At $19.968\,\mu$s, the difference between the corrected reference $Z$ population and that of the control circuit is consistent with zero, assuming independent statistical errors and fixed assignment rates. At the same delay, the small empirical total variation distance between the spectator outcome distributions in the reference and feedback circuits indicates close agreement.

\begin{figure*}[t]
\centering
\includegraphics{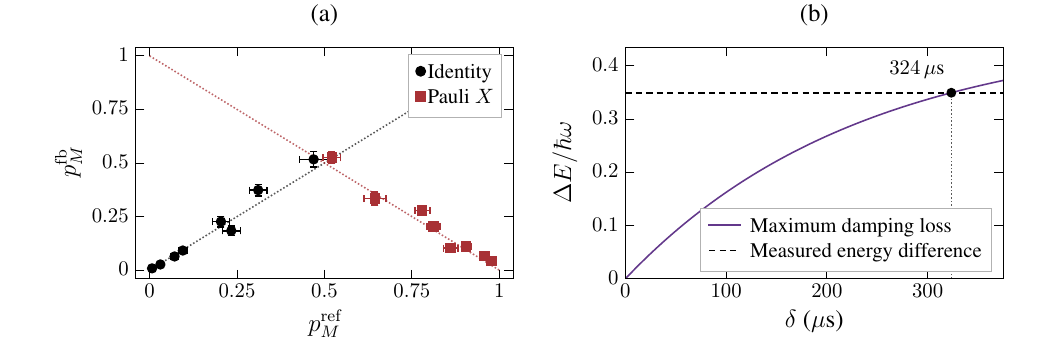}
\caption{Populations conditioned on the extraction operation for an idle of $19.968\,\mu$s. (a) Each point compares the assignment-corrected battery excitation for one spectator outcome $M$ in the reference $Z$ circuit ($p_M^{\rm ref}$) and the physical feedback circuit ($p_M^{\rm fb}$). Dotted lines show the ideal identity and inversion relations. Horizontal and vertical bars show one statistical standard error with the assignment rates held fixed. For outcomes assigned $X$, the reference excitation is high and feedback brings the population toward the ideal inversion line. (b) Maximum energy difference $\Delta E$ due to additional amplitude damping, assuming that both circuits share the same ensemble before extraction, the feedback gate is absent, and the feedback path is at most $\delta$ longer. The estimate uses the archived $T_1^B$ and Eq.~\eqref{eq:appendix-timing}. The crossing gives the minimum extra delay required under this hypothesis.}
\label{fig:appendix-feedback}
\end{figure*}

Figure~\ref{fig:appendix-feedback}(a) allows us to see directly how the battery populations change depending on the extraction operation selected by the controller. While the reference $Z$ measurements provide an estimate of the population before extraction, the feedback measurements give the population after the selected gate. At $19.968\,\mu$s, the outcomes for which the controller applies $X$ exhibit a clear reduction in the excited-state population, bringing it close to the ideal inversion of the reference population. In contrast, for the outcomes associated with the identity operation, the reference and feedback populations remain nearly identical. The reported uncertainties account for statistical fluctuations while keeping the readout calibration fixed.

We can also estimate how much work would be extracted if the recorded feedback rule were applied using ideal gates. To this end, we apply the extraction rule in postprocessing to the reference $Z$ data. Denoting the assignment-corrected battery excitation and the measured frequency of outcome $M$ by $p_M$ and $w_M$, respectively, the predicted work is $\hbar\omega \sum_{M\in\mathcal F} w_M(2p_M-1)$, where $\mathcal F$ contains the outcomes for which the controller selects $X$. At the longest delay, the predicted work is close to the measured work gain. Similarly, the final excitation probability predicted for ideal gates is close to, although slightly lower than, that measured in the physical feedback circuit.

An important question is whether the reduction in battery energy observed in the feedback experiment could instead be explained by additional relaxation associated with the timing of the conditional circuit. To assess this possibility, we assume that the two circuits share the same battery ensemble before extraction, but that the feedback circuit undergoes an additional waiting period in place of the extraction flip. If $\delta$ is an upper bound on this additional waiting time for every measurement record, and assuming zero-temperature amplitude damping with a common $T_1^B$, the apparent contribution of relaxation to the measured work gain, $\Delta W_{\rm bias}$, satisfies
\begin{equation}
\frac{\Delta W_{\rm bias}}{\hbar\omega}
\le p_{\rm ctrl}\big(1-e^{-\delta/T_1^B}\big).
\label{eq:appendix-timing}
\end{equation}
This bound follows by averaging the energy lost through relaxation over all measurement records. At the longest delay, reproducing the measured ratio of final excited-state populations through relaxation alone would require an additional waiting time of at least $T_1^B\ln(p_{\rm ctrl}/p_{\rm fb})\simeq324\,\mu$s, using the calibrated value $T_1^B=233.52\,\mu$s [Fig.~\ref{fig:appendix-feedback}(b)]. For comparison, taking $1.84\,\mu$s, the readout and feedforward interval assumed in our calibration model, as a hypothetical additional waiting time would account for only a small fraction of the observed work gain. Repeating the same analysis using only the outcomes for which the controller selects $X$ gives an even longer required waiting time.

These estimates should not be interpreted as measurements of the actual circuit latency. Rather, they quantify the additional relaxation time that would be needed to reproduce the observed population changes in the absence of the feedback flip, assuming identical initial ensembles and a common $T_1^B$. Together with the outcome-resolved populations, they support the interpretation that the observed reduction in battery energy originates from the conditional extraction operation. The remaining deviation from ideal population inversion may include contributions from gate imperfections, differences in circuit timing and readout errors.

\section{Ramsey phase and selection by battery readout}
\label{app:experiment-ramsey}

To independently verify that the phases acquired by the spectators originate from their residual $ZZ$ coupling to the battery, we perform a Ramsey experiment in which the battery is prepared alternately in $\ket0$ and $\ket1$, while the four spectators are initialized in $\ket+$. We let all five qubits evolve freely for $0$, $3$, $8$, $13$, $21$, $31$, or $43\,\mu$s. The delays are aligned in the compiled circuits, and at the end of the idle we measure the spectators in the $X$ or $Y$ basis and the battery in the $Z$ basis. For each battery preparation $b$, we construct the complex Ramsey signal $z_{j,b}=\langle X_j\rangle_b+i\langle Y_j\rangle_b$. Comparing the signals obtained for the different battery preparations allows us to isolate the occupation-dependent phase $\arg(z_{j,1}z_{j,0}^*)$, which we fit as a linear function of the idle time with a free intercept. According to the convention adopted in Eq.~\eqref{eq:HZZ}, the slope is given by $-2\pi\zeta_j$.

The weights used in the fit are obtained by propagating the statistical uncertainties of the two measured quadratures. For each complex Ramsey signal, the resulting phase variance is estimated as $(Y^2\sigma_X^2+X^2\sigma_Y^2)/(X^2+Y^2)^2$, where $X$ and $Y$ are measured independently. Since the largest spacing between successive idle times is $12\,\mu$s, the accessible phase-unwrapping window is $|\zeta_j|<41.7$ kHz, provided that the phase increment remains within $\pi$.

We also examine how the estimated frequency shifts are affected by selecting measurement records for which the reported battery occupation agrees with its initial preparation. Such a selection favours realizations in which the battery preserves its initial occupation, although it is also sensitive to errors in the battery readout. As shown in Table~\ref{tab:appendix-ramsey}, the frequency shifts obtained with and without this selection are in close agreement for all four spectators when evaluated over their respective fitting windows.

\begin{figure*}[t]
\centering
\includegraphics{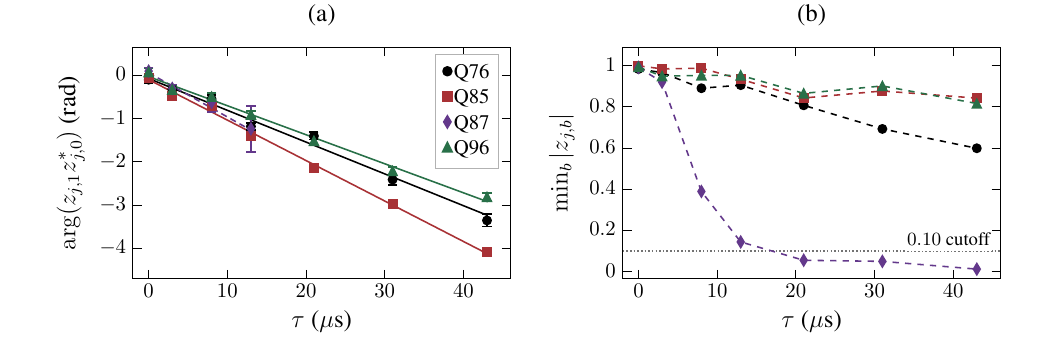}
\caption{Independent Ramsey check on the four spectators of Q86 on IBM Phoenix. The measurements cover seven nominal sensing times $\tau$. (a) Unwrapped phase $\arg(z_{j,1}z_{j,0}^*)$, where $z_{j,b}=\langle X_j\rangle_b+i\langle Y_j\rangle_b$ is the complex Ramsey signal for prepared battery bit $b$. Bars show one statistical standard error obtained by propagating the uncertainties through the phase calculation, and lines show the weighted fits. The Q87 fit uses only the early window through $13\,\mu$s (dashed). (b) The smaller amplitude $\min_b|z_{j,b}|$ for each spectator and delay. For Q87, the amplitude at long delays falls below the dotted visibility cutoff, so the corresponding phases give no reliable slope estimate. Marker styles and colors match those in (a).}
\label{fig:appendix-ramsey}
\end{figure*}

For Q76, Q85, and Q96, the Ramsey signal remains sufficiently resolved over the entire range of idle times. The situation is somewhat different for Q87, for which the weaker preparation-conditioned Ramsey amplitude falls below the visibility threshold of $0.1$ at the last three delays [Fig.~\ref{fig:appendix-ramsey}(b)]. We therefore restrict the fit for this spectator to the early-time window through $13\,\mu$s, obtaining an estimate of the residual coupling from the shorter sensing intervals, albeit with a larger uncertainty.

\begin{table}[t]
\caption{Signed Phoenix Ramsey shifts for the independent sweep. Entries are in kHz with fit standard errors in parentheses. All four estimates use the same fit window for both selections in each row. The matched measurements have a battery readout that agrees with the preparation.}
\label{tab:appendix-ramsey}
\begin{ruledtabular}
\begin{tabular}{lrrr}
Spectator & Window ($\mu$s) & All measurements & Matching readout\\
\hline
Q76 & $0$--$43$ & $11.25(70)$ & $11.69(77)$\\
Q85 & $0$--$43$ & $14.66(42)$ & $14.88(41)$\\
Q87 & $0$--$13$ & $15.96(376)$ & $16.24(376)$\\
Q96 & $0$--$43$ & $10.26(45)$ & $10.68(43)$\\
\end{tabular}
\end{ruledtabular}
\end{table}

For the repeated charging and sensing experiment, we choose the spectator readout axes directly from the archived Ramsey quadratures near $10\,\mu$s. The joint probabilities used by the controller to select the extraction pulse are instead obtained from the separate calibration procedure described in Appendix~\ref{app:hardware-depth}.

\section{Calibration and uncertainty for repeated-cycle measurements}
\label{app:hardware-depth}

Before running the repeated-cycle experiment, we calibrate the spectator measurements and determine the extraction rules independently of the work measurements. The spectator readout axes are chosen from the Ramsey quadratures near the nominal sensing time of $10\,\mu$s. We then characterize the battery readout by measuring each prepared energy eigenstate in the absence of a sensing cycle. In a second set of calibration circuits, we perform the sensing cycle without a charging pulse and measure the joint distribution of the four spectator outcomes and the final battery readout. To estimate the underlying probabilities, we apply Jeffreys-prior regularization before normalization and correct the final battery occupation by inverting the calibrated binary readout matrix. Any negative entries resulting from this inversion are set to zero, and the probabilities are normalized separately for each input state. Composing the resulting measurement instrument with the charging map $T_q$ gives $\widehat A_m$. These probabilities determine both extraction rules, which are kept fixed throughout the subsequent work measurements.

\begin{figure*}[t]
\centering
\includegraphics{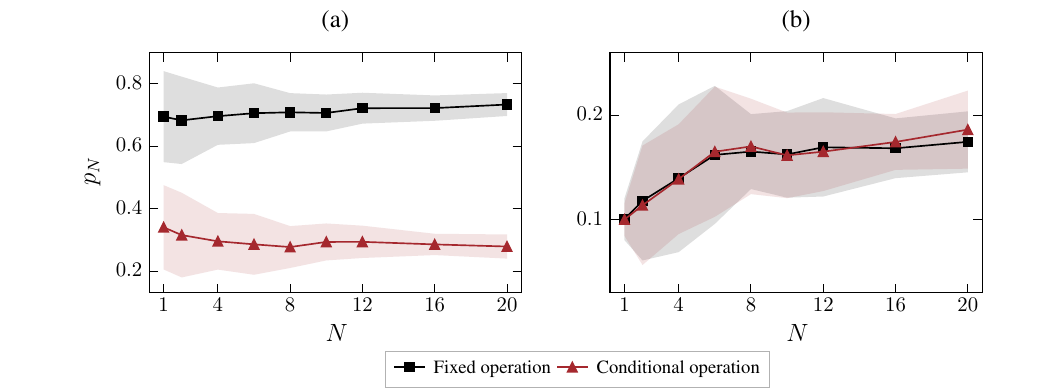}
\caption{Readout-corrected excited-state population $p_N$ of the battery after $N$ cycles on Phoenix, conditioned on spectator records selecting (a) $X$ and (b) $\id$. In the fixed-operation circuit, the same rule labels each measured record, and the identity is applied for all records. In the feedback circuit, the selected operation is applied. Markers show the readout-corrected population pooled within each group. Shading spans one sample standard deviation of the corrected populations across the phase sequences and includes statistical measurement fluctuations. The panels use different vertical scales.}
\label{fig:matched-branches}
\end{figure*}

For the real-time implementation of feedback, we store the most recent two spectator outcomes in an eight-bit register. The integer representation of this register, with the earlier outcome occupying the low-order bits, indexes the extraction decisions obtained from Eq.~\eqref{eq:matched-prediction}. For the circuit with one cycle, a four-bit register is used, while outcomes from earlier cycles in the longer circuits are stored separately. We express the extraction rule as a Boolean condition on the recent outcomes, allowing the selected pulse to be applied through a single conditional operation.

To make the comparison as consistent as possible, we retain the same Boolean condition in the fixed-operation circuit but request the same fixed action on both branches. Whenever the selected operation is $\id$, the circuit requests an idle of one calibrated $X$-gate duration. Although this matches the nominal duration of the final operation at the level of the compiled instructions, differences in the actual circuit latency may still affect the estimated work. To verify the conditional operations, we use qualification circuits for which the measured battery outcomes are generally in agreement with the expected ones, with the identity operation performing closer to the ideal case than the $X$ operation. The qualification measurements also include all three circuit types at $N=20$.

The charging-phase sequences are sampled independently, and for a circuit of length $N$ we use the first $N$ entries of the corresponding sequence. For each phase sequence and cycle number, we submit the three circuit types together. Throughout the experiment, we use the initial layout $(86,76,85,87,96)$, set the transpiler optimization level to zero, and disable dynamical decoupling as well as gate and readout twirling. The compiled circuits, individual spectator and battery measurement outcomes, and the calibration data used to determine the extraction rules are included in the data archive.

The shaded bands in Fig.~\ref{fig:phoenix-depth-sweep}(b) represent one sample standard deviation of the extracted work across the 32 charging-phase sequences. When evaluating Eq.~\eqref{eq:matched-measured-work}, we pair the measured populations according to their charging-phase sequence, so that each work estimate also includes the statistical measurement fluctuations of the corresponding circuits. To quantify the uncertainty in the mean work and the differences between the extraction protocols, we generate $4{,}000$ paired bootstrap resamples of the phase sequences. Within each resample, we retain the same sequence indices for both extraction rules and all cycle numbers, while independently drawing the binary assignment probabilities from their beta posterior distributions with Jeffreys priors.

Our primary comparison is the work gain at $N=16$. To examine whether the conditional work approaches a plateau within the experimentally accessible range, we also compare the work estimates at $N=20$ and $N=16$. We consider the work estimates equivalent within this range if the $90\%$ resampling interval for their difference lies entirely within $[-0.02,0.02]\,\hbar\omega$. Repeating the analysis with $100{,}000$ resamples and a different random seed gives a similar interval, which remains within the prespecified equivalence margin. As a further check on the effect of readout correction, we calculate the gain at $N=16$ directly from the raw measurement probabilities and find that it remains essentially unchanged. The corresponding values for all cycle numbers are shown in Fig.~\ref{fig:phoenix-depth-sweep}(b), and the exact values are given in \texttt{results/energy-budget.csv} of the data archive~\cite{elyasi2026zenodo}.

Finally, to examine the origin of the observed gain, we compare the final battery populations grouped according to the extraction operation selected by the controller, as shown in Fig.~\ref{fig:matched-branches}. At $N=16$, for the records associated with the $X$ operation, the excited-state population in the feedback circuit is considerably lower than that in the fixed-operation circuit and is close to the ideal inversion. In contrast, for records associated with $\id$, the corresponding populations remain nearly unchanged. A similar behaviour is observed at $N=20$. These comparisons show that the reduction in battery excitation occurs predominantly for those measurement records for which the controller applies the extraction flip. The remaining deviations from ideal inversion can arise from pulse imperfections, measurement errors and battery relaxation during the final circuit operations.

\bibliography{references}

\end{document}